\documentclass{aa} 
\usepackage{txfonts}
\usepackage[utf8]{inputenc}
\usepackage{float}
\graphicspath{ {images/} }
\usepackage{placeins}
\usepackage{lscape}
\usepackage{pdflscape}
\usepackage{amsmath}
\usepackage[flushleft]{threeparttable}
\usepackage{tablefootnote}
\usepackage{comment}
\usepackage{graphicx,amssymb}
\usepackage{natbib}
\usepackage[normalem]{ulem}
\usepackage{rotating}
\bibpunct{(}{)}{;}{a}{}{,}
\usepackage{hyperref}
\usepackage{multirow}
\usepackage{booktabs}
\usepackage{pgfplotstable}
\usepackage{xstring}
\usepackage{etoolbox}
\pgfplotsset{compat=1.18}
\hypersetup{
    colorlinks=true,
    linkcolor=blue,
    filecolor=blue,      
    urlcolor=blue,
    citecolor=blue,
}
\usepackage{subcaption}

\usepackage{nameref}
\usepackage{varioref}
\usepackage{cleveref}
\usepackage{lineno}
\begin{document} 

\title{Properties of giant \ion{H}{ii} regions of M33 at low radio frequencies: implications for spectral energy distributions of galaxies}
\titlerunning{Giant \ion{H}{ii} regions of M33 at low radio frequencies}

\author{M. Khatami\inst{1}
	\and F. S. Tabatabaei\inst{2,3}
	\and M. T. Mirtorabi\inst{1,4}
	\and M. R. Nasirzadeh\inst{2}
	\and H. Intema\inst{5}
	\and V. Heesen\inst{6}
	\and K. T. Chy{\.z}y\inst{8}
	\and T. Shimwell\inst{5,7}
	\and S. Taziaux\inst{9,10}}
 \authorrunning{Khatami et al.}
\institute{
	Department of Fundamental Physics, Faculty of Physics,
	Alzahra University, Tehran, Iran
	\and
	School of Astronomy, Institute for Research in Fundamental Sciences,
	Tehran, Iran
	\and
	I. Physik. Institut, University of Cologne,
	50937 Cologne, Germany
	\and
	ICRANet, Piazza della Repubblica 10,
	65122 Pescara, Italy
	\and
	Leiden Observatory, Leiden University, The Netherlands
	\and
	Hamburger Sternwarte, University of Hamburg,
	Gojenbergsweg 112, 21029 Hamburg, Germany
	\and
	ASTRON, The Netherlands Institute for Radio Astronomy,
	Postbus 2, NL-7990 AA, Dwingeloo, The Netherlands
	\and
	Astronomical Observatory, Jagiellonian University,
	ul. Orla 171, 30-244 Kraków, Poland
	\and
	Ruhr University Bochum, Faculty of Physics and Astronomy, Astronomical Institute (AIRUB), Universitätsstraße 150, 44801 Bochum, Germany 
	\and
	CSIRO Space and Astronomy, PO Box 1130, Bentley, WA 6102, Australia }

\date{\today}
      
\abstract
{Unlike classical \ion{H}{ii} regions, giant \ion{H}{ii} regions can host non-thermal sources that produce synchrotron radiation. Nearby giant \ion{H}{ii} regions are therefore ideal laboratories for studying the poorly understood roles of thermal and non-thermal processes in shaping the interstellar medium in galaxies. Using LOFAR, GMRT, and VLA observations of M33, we present the radio continuum spectral energy distributions (SEDs) of nine well-known giant \ion{H}{ii} regions in M33 namely NGC~604, NGC~595, NGC~592, NGC~588, IC~142, B~691, IC~131, IC~132, and IC~133 to disentangle the relative contributions of thermal free–-free emission and non-thermal synchrotron emission down to low frequencies and investigate the associated opacity and absorption effects. We use Bayesian Markov Chain Monte Carlo (MCMC) inference to fit various optically thin and thick models to the radio fluxes spanning from 8.3~GHz down to 144~MHz. We find that all sources favour the inclusion of both thermal and non-thermal components, and that free–-free absorption (FFA) is a common feature. Except for NGC 588, FFA occurs in an inhomogeneous distribution of the absorbing medium within these \ion{H}{ii} complexes, where the 144 MHz optical depth ranges from \(\sim \)3 (NGC~595 and NGC~604) to \(\sim \)280 (IC~133) across the sample. At this frequency, the thermal fraction decreases with increasing optical depth, as expected. We also find that the non-thermal spectral index becomes steeper with an increasing synchrotron covering fraction. This is expected given that the synchrotron emission has a diffuse, extended component along the line of sight with a relatively steep spectrum, which is unveiled when the flatter-spectrum component emitted from the \ion{H}{ii} complex is blocked due to internal FFA. A similar process can potentially explain the lack of the expected low-frequency flattening observed in inclined galaxies.}
           
\maketitle
\nolinenumbers
\section{Introduction}
Giant \ion{H}{ii} regions host complexes of young massive OB star clusters providing
strong sources of ionising UV photons. While a classical \ion{H}{ii} region is typically a localised bubble created by a single star or small handful of stars, a giant \ion{H}{ii} complex is a massive, multi-generation starburst system which can have a large impact on reshaping their host galaxy.  Their structure is a chaotic network of interconnected shells, filaments, cavities, and superbubbles, compared to the relatively simple, uniform Strömgren sphere or expanding bubble of classical \ion{H}{ii} regions. Giant \ion{H}{ii} complexes can inject cosmic rays and amplify magnetic fields in their surroundings as some stars evolve into their supernova phase. Consequently, giant \ion{H}{ii} regions can exhibit both thermal free--free and nonthermal synchrotron emission, leading to radio spectra that can be more complex than those of classical \ion{H}{ii} regions whose emission is dominated by thermal free--free radiation \citep{Mezger}. In \ion{H}{ii} regions, free--free opacity increases toward low frequencies and can produce a spectral turnover. The Orion Nebula provides a well-studied example of this thermal free--free behaviour \citep{wilson2013tools}. However, the low-frequency radio properties of extra-galactic giant \ion{H}{ii} regions, such as NGC~604 which is the second brightest in the local galaxy group \citep{Miura2010}, remain poorly characterised because their studies have been limited by the relatively coarse angular resolution of low-frequency radio observations \citep{Is1,hummel}.
Low-frequency radio continuum observations provide a powerful probe of the physical processes
that shape the interstellar medium (ISM) in star-forming galaxies. At radio wavelengths, the continuum emission is produced primarily by two mechanisms: thermal free--free radiation from ionised gas associated with recent massive star formation, and nonthermal synchrotron emission from relativistic electrons accelerated in supernova remnants (SNRs) and propagating through galactic magnetic fields \citep{Condon}. In addition, runaway massive stars can produce bow shocks through the interaction of their stellar winds with the surrounding interstellar medium, where particles may be accelerated to relativistic energies. Nonthermal radio emission detected from such bow shocks suggests that they may also contribute to synchrotron emission \citep{Benaglia2010,Moutzouri2022}. Both thermal and nonthermal radio components can be modified by absorption, whose effects become increasingly important toward low frequencies. The advent of modern low-frequency interferometers such as LOFAR has enabled sensitive, high-resolution imaging of nearby galaxies below a few hundred megahertz, opening a new window
on free--free absorption, synchrotron ageing, and propagation effects. In particular, the
spectral energy distribution (SED) of radio emission at low frequencies carries information on
the density and distribution of ionised gas, the magnetic field strength, and the injection and
transport of cosmic-ray electrons. Studying these processes on sub-galactic scales is essential
for disentangling thermal and nonthermal contributions and for understanding how local
conditions shape the observed radio spectra.

\ion{H}{ii} regions are among the most prominent tracers of recent massive star formation in galaxies.
They consist of photoionised gas surrounding young O- and early B-type stars embedded within
their natal molecular clouds. Only stars more massive than $\sim8\,M_\odot$ contribute
significantly to both the ionisation of \ion{H}{ii} regions and the production of Type~II and Type~Ib
supernovae, which are widely regarded as the primary acceleration sites of cosmic-ray electrons
in normal galaxies \citep{Condon}. The characteristic lifetimes of these massive stars
($\lesssim3\times10^{7}$~yr) and of the relativistic electrons responsible for synchrotron
emission ($\lesssim10^{8}$~yr) imply that radio observations of \ion{H}{ii} regions and associated
structures trace very recent star-formation activity \citep{Hunt1}.

M33 (NGC~598), the Triangulum Galaxy, provides an ideal laboratory for studying the radio
properties of individual \ion{H}{ii} regions. At a distance of 840~kpc ($1\arcsec \simeq 4$~pc;
\citealt{freedman}), M33 is sufficiently nearby that its giant \ion{H}{ii} complexes can be spatially
resolved, while its moderate inclination (inclination$\simeq56\degr$; \citealt{regan})
minimises line-of-sight confusion. This proximity makes it possible to separate the thermal,
nonthermal, and absorption properties of individual
star-forming complexes, providing insights that would be
difficult to obtain for more distant galaxies. Compared to M31, M33 hosts a rich population of giant \ion{H}{ii}
regions spanning a wide range of luminosities, sizes, and morphologies \citep{Gordon}. These
complexes are preferentially distributed along the spiral arms and closely trace the large-scale
structure of the galaxy \citep{Georgelin,Boulesteix}, making them valuable probes of the
interaction between massive star formation and the surrounding ISM.

The radio SEDs of normal galaxies have been extensively studied at centimetre wavelengths
\citep{Condon,F2017}, where the emission is generally optically thin. At lower frequencies, however,
spectral curvature and turnovers are frequently observed \citep{marvil,Chyzy2018}. Early studies of integrated galaxy
spectra reported systematic flux suppression below $\sim100$~MHz and attributed it to free--free
absorption by cool ionised gas with a small filling factor \citep{Is1}. However, a subsequent work showed
that such absorption does not correlate strongly with galaxy inclination and is unlikely to be
explained by a simple homogeneous absorbing medium \citep{hummel,marvil}. Alternative interpretations invoke different energy-loss mechanisms at frequencies below and above 1 GHz \citep{hummel}.

When individual \ion{H}{ii} regions rather than integrated galactic emission are considered, the physical situation can differ substantially. Classical \ion{H}{ii} regions typically have electron temperatures
of order $10^{4}$~K and emission measures of $\sim10^{3}$~pc~cm$^{-6}$, implying that they are
generally optically thin at GHz frequencies and only weakly absorbing at low frequencies
\citep{Is1}. Moreover, \ion{H}{ii} regions occupy only a small fraction of the volume of star-forming
galaxies, limiting their global impact on integrated radio spectra.

Previous radio studies of \ion{H}{ii} regions in M33 have provided important insights into their thermal
and nonthermal properties. Using matched-resolution radio continuum data at 1.4 and 5~GHz,
\citet{vial2} derived spectral indices for compact sources associated with H$\alpha$ emission and
found that most are consistent with thermal free--free radiation, while a small subset shows
dominant nonthermal emission. Using a method based on correcting the H$\alpha$ emission for
dust extinction, the thermal and nonthermal emission from these \ion{H}{ii} regions was presented at 90\arcsec angular resolution \citep{F2007b} and 15\arcsec \citep{Tabatabaei2022}. They found significant nonthermal emission at cm wavelengths from some of these giant \ion{H}{ii} regions. Very compact and dense \ion{H}{ii} regions, classified as ultra-dense
(UD) \ion{H}{ii} regions, have been identified based on their rising radio spectra at high frequencies
and are interpreted as extremely young, dust-embedded star-forming regions \citep{J,Hunt1}.
Supernova remnants embedded within \ion{H}{ii} regions have also been identified in M33, notably in
NGC~592, and can contribute significantly to the nonthermal radio emission
\citep{Gordon1993,Gordon}.
In this work, we use low-frequency radio continuum data from LOFAR/LoTSS, complemented by GMRT and VLA/Effelsberg observations, to study the radio SEDs of nine giant \ion{H}{ii} regions in M33. The SEDs extend from 144~MHz to GHz frequencies. For NGC~604, NGC~595, NGC~592, IC~142, and IC~131, the VLA C-band sub-band measurements provide spectral coverage from 5.05 to 7.59~GHz, while the available high-frequency measurements for NGC~588, IC~132, and IC~133 extend to 8.3~GHz.
By modelling the thermal and nonthermal components and accounting for free--free absorption and partial covering where required, we aim to characterise the physical origin of the diverse low-frequency spectral behaviours observed among these regions. This approach allows us to quantify the relative importance of ionised-gas opacity, synchrotron emission, and local absorption geometry in shaping the radio spectra of star-forming regions on resolved scales. 

The paper is organised as follows. Following this introduction,
Sect.~\ref{sec2} presents the observations and radio continuum data
used in this study. Sect.~\ref{sec3} describes the measurement of the
integrated radio flux densities for the selected \ion{H}{ii} regions.
Sect.~\ref{sec4} introduces the radio SED models considered for the
nine giant \ion{H}{ii} complexes. Sect.~\ref{sec5} describes the Bayesian MCMC fitting procedure.
Sect.~\ref{SEDResult} presents the SED modelling results. Sect.~\ref{Dis} discusses the physical interpretation of the results, including free--free opacity, thermal and nonthermal contributions,
absorption geometry, the origin of the synchrotron emission. Sect.~\ref{co} summarises the main conclusions. Finally, Appendix~\ref{app:apertures} provides further details of the aperture definition and integrated-flux measurement procedure, while Appendix~\ref{app:flux_components} presents the posterior-derived thermal and nonthermal flux components used in the thermal-fraction analysis.
\section{Data}\label{sec2}
For this study, M33 was observed with multiple radio telescopes, including the Low Frequency Array (LOFAR), the Giant Metrewave Radio Telescope (GMRT), and the Karl G. Jansky Very Large Array (VLA), at different frequencies. The data used in this study, including resolution, rms noise, and telescope details, are summarised in Table~\ref{table:Images}.

\subsection{Sample selection}
As mentioned earlier, giant \ion{H}{ii} complexes are distinctive star-forming environments ionised by star clusters containing tens to hundreds of OB stars, where thermal free--free and nonthermal synchrotron emission can both contribute to the observed radio spectrum \citep{Tabatabaei2022}. A detailed study of their radio SEDs is therefore essential to investigate the relative contributions of thermal and nonthermal emission in the presence of free--free absorption (FFA).
This study focuses on nine well-known giant \ion{H}{ii} regions: NGC~588, NGC~592, NGC~595, NGC~604, IC~131, IC~132, IC~133, IC~142, and B~691. Other radio sources detected in M33, including supernova remnants, smaller or more compact \ion{H}{ii} regions, and diffuse radio structures, are beyond the scope of the present study and will be investigated elsewhere.
\subsection{LOFAR observations}
M33 has been observed by LOFAR as part of the LOFAR Two-metre Sky Survey (LoTSS) project for a total observing time of about {eight} hours. For our data, three pointings were combined and CLEANed with WSClean and the main CLEAN parameters are: robust = $-0.15$, multiscale = yes, number of iterations = $50000$ and WSClean-{version} = $2.10$. The $(u,v)$ data were calibrated and imaged using a pipeline written by Tim Shimwell. The minimum uv-{cut} is $20 \lambda$, equating to $2.8\degr$ for the largest angular scale \citep{lofar}. 
The final image is shown as contours in Fig.~\ref{M33-144} with an rms noise level of 160\,$\mu$Jy\,beam$^{-1}$ at 15\arcsec resolution.
\subsection{GMRT observations}
\begin{figure*}[h!]
	\centering
	\includegraphics[width=\textwidth]{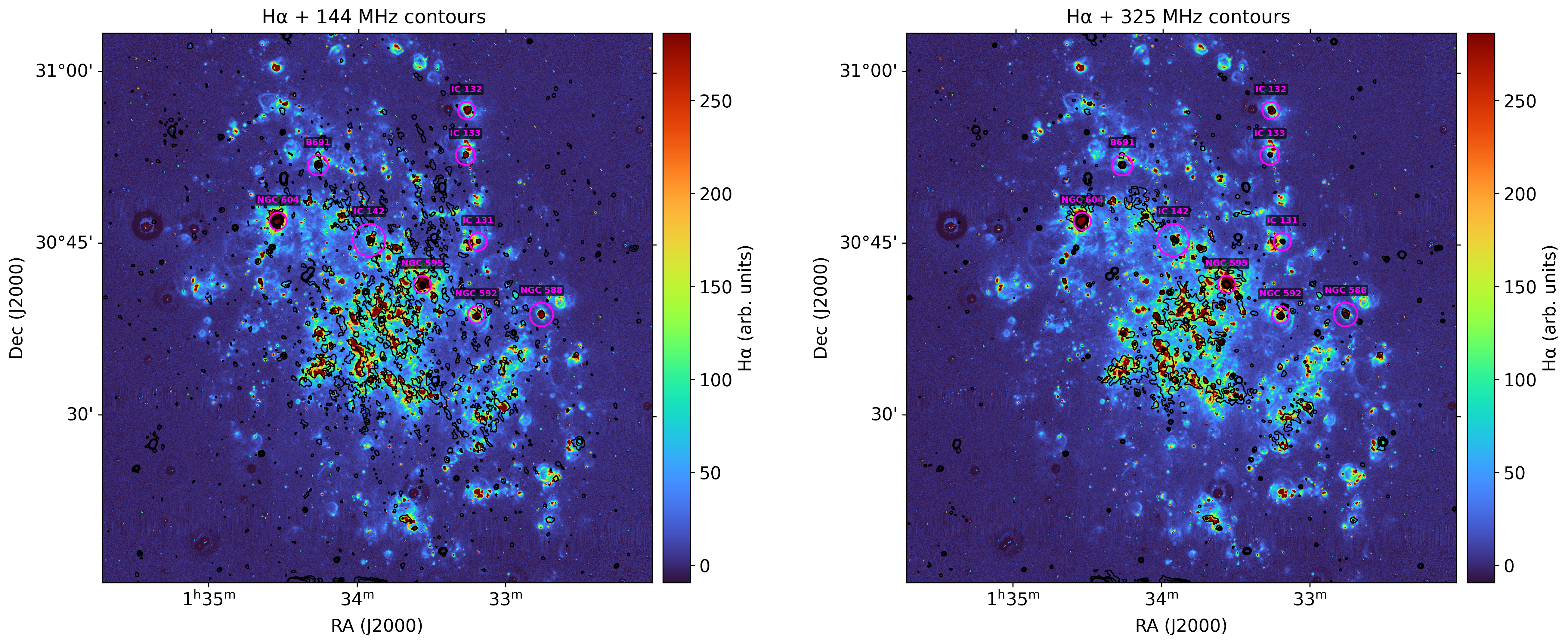}
	\caption{Radio continuum emission from M33 at 144~MHz
		(left) and 325~MHz (right), shown as contours overlaid on an
		H$\alpha$ image. The angular resolutions are 15\arcsec\ and
		11\arcsec, respectively, and the corresponding rms noise levels
		are listed in Table~\ref{table:Images}. Contours are at 3, 9, 15,
		and 24 times the rms noise.}
	\label{M33-144}
\end{figure*}

M33 was observed with GMRT at 235 and 325~MHz (Proposal code: $31\_078$). We used a three-pointing mosaic to cover the entire galaxy (at 235~MHz, one pointing was enough). The data were reduced and calibrated using the Source Peeling and
Atmospheric Modeling (SPAM) pipeline \citep{Intema}.
Facet-based imaging with robust weighting was used to image the data.
During deconvolution, CLEAN masks were defined, and the images were
cleaned down to a threshold of \(2\sigma_{\rm rms}\), where
\(\sigma_{\rm rms}\) was measured near the image centre. The resulting maps have an rms noise of 208\,$\mu$Jy\,beam$^{-1}$ at 235~MHz and 98\,$\mu$Jy\,beam$^{-1}$ at 325~MHz at 13\arcsec and 11\arcsec angular resolution, respectively.
Fig.~\ref{M33-144} presents an optical image of M33 \citep{M33Ha} with overlaid radio continuum contours at
144~MHz and 325~MHz. The two prominent \ion{H}{ii} complexes NGC~604 and NGC~595 are the brightest radio sources at both frequencies. The radio emission associated with
the \ion{H}{ii} regions closely follows the large-scale spiral structure of M33,
with the detected complexes distributed predominantly along the galactic arms,
consistent with their association with recent massive star formation.

\subsection{VLA observations}

The VLA observations of M33 at 1.5 and 6.3~GHz,
	including C- and D-array configurations, are described
	by \citet{Tabatabaei2022}. The radio maps were
	combined with Effelsberg single-dish data to recover
	extended emission. The original L-band and C-band
	maps have rms noise levels of 37~$\mu$Jy\,beam$^{-1}$
	at 15\arcsec\ resolution and 6~$\mu$Jy\,beam$^{-1}$
	at 9.35\arcsec\ resolution, respectively. For the
	present study, the maps were matched to a common
	angular resolution of 15\arcsec, corresponding to
	approximately 61~pc at a distance of 840~kpc.
	The matched-resolution maps have rms noise levels
	of 39 and 8~$\mu$Jy\,beam$^{-1}$ at 1.5 and
	6.3~GHz, respectively, both at 15\arcsec\ resolution.
	In addition, 16 sub-band images spanning the
	5.05--7.59~GHz frequency range of the VLA C-band
	observations were used to improve the high-frequency
	sampling of the radio SEDs of NGC~604, NGC~595,
	NGC~592, IC~142, and IC~131. B~691 falls near the
	low-sensitivity edge of the C-band mosaic, resulting
	in noisy sub-band maps. Therefore, we use only the
	wide-band 6.3~GHz measurement for this source. The remaining regions, NGC~588, IC~132, and IC~133,	were not covered by the VLA C-band observations.
	For these sources, Table~\ref{tab:hii_fluxes_ropt} shows the 8.3~GHz flux densities of \citet{F2007b} after correcting for their different aperture size.
	 
\begin{table}[h]
\caption{Data of M33 used in this study}            
\label{table:Images}     
\centering                         
\begin{tabular}{c c c c}       
\hline\hline                
Wavelength & Resolution & rms noise & Telescope \\  
\hline                      
   2 m & 15\arcsec & 160\,$\mu$Jy\,beam$^{-1}$ & LOFAR \\     
   1.27 m & 13\arcsec & 208\,$\mu$Jy\,beam$^{-1}$ & GMRT \\ 
   92 cm & 11\arcsec & 98\,$\mu$Jy\,beam$^{-1}$ & GMRT \\ 
   20 cm & 15\arcsec & 39\,$\mu$Jy\,beam$^{-1}$ & VLA+Effelsberg \\ 
   5 cm & 15\arcsec & 8\,$\mu$Jy\,beam$^{-1}$ & VLA+Effelsberg \\ 
\hline                                  
\end{tabular}
\end{table}
\section{Integrated flux densities}\label{sec3}
To ensure that the same sky area is sampled at every frequency, we defined a common valid-pixel mask from the 235~MHz image, which has the lowest surface-brightness sensitivity in our data set. We clipped the 235~MHz map at zero level to exclude negative bowls and low-level artefacts, converted it to a binary mask, and multiplied this mask into all other beam-matched maps before measuring flux densities. Integrated radio flux densities were measured for the nine giant \ion{H}{ii} complexes in M33 over the frequency range 144 MHz--8.3 GHz, depending on the available data for each source. Flux densities were extracted using circular aperture photometry implemented in the Python package {\tt photutils}. For each region, pixels within the aperture were summed and converted from Jy\,beam$^{-1}$ to Jy multiplying by the beam solid angle. A local background level, estimated as the sigma-clipped mean in an annular region at $1.5$--$2.5\times$ the aperture radius, was subtracted before integration, so the same physical region is sampled at all frequencies. The background rms noise ($\sigma_{\rm rms}$), estimated as the sigma-clipped standard deviation in the same annulus, was used for the statistical uncertainty as described below. The resulting flux densities, listed in Tables~\ref{tab:hii_fluxes_ropt} and \ref{tab:cband_photometry}, were extracted within the $R_{1\sigma}$ aperture defined by the $1\sigma$ optical isophote in the H$\alpha$ image. The same aperture was applied to all beam-matched radio maps. This approach ensures that a consistent physical region is sampled at all frequencies, thereby minimising systematic effects related to aperture mismatches. The excluded lowest-frequency C-band sub-band at 5.05~GHz is listed in Table~\ref{tab:cband_photometry} for completeness. The measured fluxes exhibit a variety of spectral behaviours, including sources that remain bright toward low frequencies as well as regions showing a clear suppression of emission below a few hundred MHz.
\begin{table*}[ht]
\caption{
	Integrated radio flux densities 
}
	\label{tab:hii_fluxes_ropt}
	\centering
	\setlength{\tabcolsep}{5pt}
	\renewcommand{\arraystretch}{1.12}
	
	\begin{tabular}{lccccc}
		\toprule
		Region
		& 144~MHz
		& 235~MHz
		& 325~MHz
		& 1.5~GHz
		& 8.3~GHz (6.3~GHz for B~691) \\
		\midrule
		
		NGC~588
		& $6.51 \pm 0.65$
		& $9.07 \pm 0.91$
		& $7.55 \pm 0.60$
		& $8.17 \pm 0.41$
		& $8.12 \pm 0.09$ \\
		
		NGC~604
		& $46.02 \pm 4.60$
		& $56.14 \pm 5.61$
		& $69.60 \pm 5.57$
		& $66.19 \pm 3.31$
		& -- \\
		
		NGC~595
		& $22.21 \pm 2.22$
		& $29.25 \pm 2.93$
		& $31.24 \pm 2.50$
		& $27.16 \pm 1.36$
		& -- \\
		NGC~592
		& $10.25 \pm 1.03$
		& $10.54 \pm 1.05$
		& $8.92 \pm 0.71$
		& $7.96 \pm 0.40$
		& -- \\
		
		IC~142
		& $27.24 \pm 2.72$
		& $31.17 \pm 3.12$
		& $13.28 \pm 1.06$
		& $15.80 \pm 0.79$
		& -- \\
		B~691
		& $17.32 \pm 1.73$
		& $16.26 \pm 1.63$
		& $12.79 \pm 1.02$
		& $10.28 \pm 0.51$
		& $3.87 \pm 0.19$ \\
		IC~131
		& $4.04 \pm 0.40$
		& $4.06 \pm 0.41$
		& $3.43 \pm 0.27$
		& $4.88 \pm 0.24$
		& -- \\
		
		IC~132
		& $6.16 \pm 0.62$
		& $7.17 \pm 0.72$
		& $4.72 \pm 0.38$
		& $6.61 \pm 0.33$
		& $5.86 \pm 0.06$ \\
		
		IC~133
		& $6.02 \pm 0.60$
		& $7.23 \pm 0.72$
		& $2.95 \pm 0.24$
		& $6.95 \pm 0.35$
		& $11.80 \pm 0.14$ \\
	
		\bottomrule
	\end{tabular}
	\tablefoot{The values measured within the $R_{1\sigma}$ optical-isophotal aperture for the nine giant \ion{H}{ii} regions in M33. Flux densities are given in mJy.}
\end{table*}

The uncertainty of each integrated flux-density measurement includes
contributions from the absolute flux-scale calibration, map noise, and,
where applicable, the base-level uncertainty of the single-dish data
\citep{F2017}. The calibration contribution is expressed as $\delta_{\rm cal}=f_{\rm cal}S_{\nu}$ where \(S_{\nu}\) is the measured integrated flux density and
\(f_{\rm cal}\) is the fractional calibration uncertainty. We adopted calibration uncertainties of approximately \(10\%\) for the LOFAR data, and band-dependent floors of \(10\%\) at 235~MHz and \(8\%\) at 325~MHz for the GMRT data, reflecting the reduced flux-scale reliability of the three-pointing low-frequency mosaics. For the VLA and Effelsberg measurements, we adopted a calibration uncertainty of \(5\%\) at both 1.5~GHz and 6.3~GHz. For the 8.3~GHz literature measurements, we retained the published uncertainties. The uncertainty associated with map fluctuations was calculated as $\delta_{\rm rms} = \sigma_{\rm rms}\sqrt{N_{\rm beam}}$ where \(\sigma_{\rm rms}\) is the local rms noise and
\(N_{\rm beam}\) is the number of independent synthesised beams
contained within the source aperture. For an aperture containing
\(N_{\rm pix}\) pixels,
\begin{equation}
	N_{\rm beam}
	=
	\frac{N_{\rm pix}a^{2}}
	{1.133\,\theta_{\rm maj}\theta_{\rm min}},
\end{equation}

where \(a\) is the pixel size and \(\theta_{\rm maj}\) and
\(\theta_{\rm min}\) are the major and minor full width at half maximum (FWHM) axes of the
synthesised beam.

For the Effelsberg data, the contribution from the uncertainty in the
map base level was estimated as $\delta_{\rm base}
=
\sigma_{0}N_{\rm beam}$ where \(\sigma_{0}\) is the zero-level uncertainty, for which we
adopted \(\sigma_{0}=0.2\sigma_{\rm rms}\) \citep{F2017}. The total
flux-density uncertainty was then obtained by adding the relevant
terms in quadrature:
\begin{equation}
	\delta S_{\nu}
	=
	\sqrt{
		\delta_{\rm cal}^{2}
		+
		\delta_{\rm rms}^{2}
		+
		\delta_{\rm base}^{2}
	}.
\end{equation}
The map-noise contribution is below \(1\%\) of the integrated flux
density for the sources considered here, and the uncertainty budget
is therefore generally dominated by the flux-scale calibration term.
The final uncertainties reported in Tables~\ref{tab:hii_fluxes_ropt} and \ref{tab:cband_photometry} were used in the subsequent SED fits.
\section{Modelling the radio SEDs}\label{sec4}
The radio continuum spectrum of a classical \ion{H}{ii} region is
generally governed by thermal free--free emission and may show a
low-frequency turnover as the free--free optical depth increases.
However, giant \ion{H}{ii} regions may be more complex than this
classical case.

In addition to thermal emission from ionised gas, they may contain
nonthermal synchrotron emission produced by cosmic-ray electrons
accelerated in supernova remnants or by massive-star feedback. Their
observed radio SEDs can be shaped by a combination of thermal
free--free emission, synchrotron radiation, and free--free absorption.
We consider a sequence of physically motivated models, starting
from the purely thermal case and then adding synchrotron emission, homogeneous free--free absorption, and finally inhomogeneous free--free absorption.

Homogeneous free--free absorption models assume that the absorbing ionised
gas covers the synchrotron-emitting region uniformly, producing an
attenuation proportional to \(e^{-\tau_{\rm ff}}\). Such models have been
used to describe low-frequency turnovers in radio SEDs of star-forming
systems \citep{Galvin2018}. However, the ionised gas in giant
star-forming complexes is expected to be clumpy and structured.
In this case, a uniform absorbing medium may provide an oversimplified description of the absorption geometry, and an inhomogeneous model provides an alternative phenomenological description in which only part of the synchrotron-emitting region is viewed through the absorbing ionised gas.
The following subsections define the spectral models considered in this work; the MCMC fitting and model-selection procedure is described in Sect.~\ref{sec5}.
\subsection{Classical thermal free--free model}

The simplest case is a purely thermal \ion{H}{ii} region, in which the
radio continuum emission is produced solely by free--free radiation from ionised
gas. For a homogeneous source, the thermal spectrum can be written as
\begin{equation}
	S_{\nu}^{\rm th}
	=
	A_{\rm T}\left(\frac{\nu}{\nu_{\rm t}}\right)^2
	\left(1-e^{-\tau_{\rm ff}}\right),
\end{equation}
where \(A_{\rm T}\) is the normalisation, \(\nu_{\rm t}\) is the turnover
frequency, and \(\tau_{\rm ff}\) is the free--free optical depth. We
parameterise the frequency dependence of the optical depth as
\begin{equation} \label{eqeq}
	\tau_{\rm ff}(\nu)
	=
	\left(\frac{\nu}{\nu_{\rm t}}\right)^{-2.1}.
\end{equation}
In physical terms, $\nu_{\rm t}$ depends on the electron temperature $T_{\rm e}$ and emission measure $EM$, with $\tau_{\rm ff} \propto T_{\rm e}^{-1.35}\,\nu^{-2.1}\,EM$ and $\tau_{\rm ff}(\nu_{\rm t})\equiv 1$, so that $\nu_{\rm t} \propto T_{\rm e}^{-0.64}\,EM^{0.48}$. In the present modelling, $\nu_{\rm t}$ is fitted as an effective parameter: for the typically assumed $T_{\rm e}\sim10^4$~K, a larger $\nu_{\rm t}$ corresponds to a larger $EM$ and hence greater free--free opacity along the line of sight.
At frequencies much higher than the turnover frequency,
\(\tau_{\rm ff}\ll 1\), and the spectrum approaches the optically thin
free--free form, \(S_{\nu}\propto \nu^{-0.1}\). At frequencies below the
turnover, \(\tau_{\rm ff}\gg 1\), and the emission approaches the
optically thick Rayleigh--Jeans limit, \(S_{\nu}\propto \nu^{2}\)  \citep{CR2016}. This model describes the classical thermal case and serves as a reference for comparison with more complex models.
\subsection{Optically thin thermal and nonthermal emission model}
If the ionised gas is optically thin over the observed frequency range, but
a nonthermal component is also present, the total radio continuum emission
can be described as the superposition of thermal free--free and synchrotron radiation:
\begin{equation}
	S_{\nu}
	=
	A_{\rm T}
	\left(\frac{\nu}{\nu_0}\right)^{-0.1}
	+
	A_{\rm NT}
	\left(\frac{\nu}{\nu_0}\right)^{\alpha_{\rm NT}},
\end{equation}
where \(A_{\rm T}\) and \(A_{\rm NT}\) are the thermal and nonthermal
normalisations at the reference frequency \(\nu_0 = 1.5\,\mathrm{GHz}\),
respectively. The parameter \(\alpha_{\rm NT}\) is the synchrotron spectral
index and reflects the energy distribution of the relativistic electron
population. This model assumes that both components are optically thin over
the fitted frequency range and therefore contains no free--free absorption
term.
\subsection{Homogeneous free--free absorption model}
We next consider the optically thick condition in which the synchrotron emission from nonthermal plasma is absorbed by a homogeneous screen of ionised gas. In this model, the
absorbing medium is assumed to uniformly cover the synchrotron-emitting region, so
that the nonthermal component is attenuated by a factor
\(e^{-\tau_{\rm ff}}\). The total spectrum is written as
\begin{equation}
	S_{\nu}
	=
	A_{\rm T}\left(\frac{\nu}{\nu_{\rm t}}\right)^2
	\left(1-e^{-\tau_{\rm ff}}\right)
	+
	A_{\rm NT}
	\left(\frac{\nu}{\nu_0}\right)^{\alpha_{\rm NT}}
	e^{-\tau_{\rm ff}},
\end{equation}
where \(A_{\rm T}\) is the normalisation of the thermal free--free component,
\(A_{\rm NT}\) is the normalisation of the intrinsic synchrotron component,
\(\alpha_{\rm NT}\) is the optically thin synchrotron spectral index, and
\(\nu_{\rm t}\) is the turnover frequency. The free--free optical depth is
parameterised as Eq.~(\ref{eqeq}). This model represents the standard homogeneous free--free absorption scenario.
It is used to test whether a simple uniform absorbing screen can reproduce
the observed low-frequency curvature before introducing a more complex
absorption geometry.
\subsection{Inhomogeneous free--free absorption model}
The ionised gas in giant \ion{H}{ii} regions is expected to be structured and clumpy rather than uniformly distributed. In such environments, a uniform absorbing screen may produce
a low-frequency turnover that is too sharp, while a clumpy medium can produce
smoother spectral curvature. We therefore also consider an
inhomogeneous free--free absorption model \citep{Bicknell1997,Tingay2003,Mutie2025}.

In this model, a fraction $f_{\rm cov}$ of the
synchrotron-emitting region is viewed through the absorbing
ionised gas, while the remaining fraction, $1-f_{\rm cov}$,
is uncovered by the absorbing medium and, hence, unattenuated. The total spectrum is
written as
\begin{equation}
	S_{\nu}
	=
	A_{\rm T}\left(\frac{\nu}{\nu_{\rm t}}\right)^2
	\left(1-e^{-\tau_{\rm ff}}\right)
	+
	A_{\rm NT}  
	\left(\frac{\nu}{\nu_0}\right)^{\alpha_{\rm NT}}
	\left[(1-f_{\rm cov})+f_{\rm cov}e^{-\tau_{\rm ff}}\right],
\end{equation}
where \(A_{\rm T}\) is the normalisation of the thermal free--free component,
\(A_{\rm NT}\) is the normalisation of the intrinsic synchrotron component,
\(\alpha_{\rm NT}\) is the optically thin synchrotron spectral index, and
\(f_{\rm cov}\) is the covering fraction. We note that \(f_{\rm cov}=1\) refers to the homogeneous absorption of the synchrotron emission. The optical depth is again parameterised as in Eq.~(\ref{eqeq}). This phenomenological inhomogeneous prescription represents
an unresolved mixture of covered and uncovered lines of sight;
it does not describe a continuous distribution of optical depths.

\section{MCMC fitting and model selection}\label{sec5}
We adopt a Bayesian approach to estimate the parameters of the radio spectral models using Markov chain Monte Carlo (MCMC) techniques. For each
model, the posterior probability distribution of the model parameters
\(\boldsymbol{\theta}\), given the observed flux densities \(D\), is written as $p(\boldsymbol{\theta}\mid D)
\propto
L(D\mid \boldsymbol{\theta})\,p(\boldsymbol{\theta})$, where \(L(D\mid \boldsymbol{\theta})\) is the likelihood function and
\(p(\boldsymbol{\theta})\) represents the prior probability distribution of
the model parameters.
Assuming independent Gaussian uncertainties on the measured flux densities,
the log-likelihood is given, up to an additive constant, by
\begin{equation}
	\ln L
	=
	-\frac{1}{2}
	\sum_i
	\left[
	\frac{
		S_{\nu,i}^{\rm obs}
		-
		S_{\nu,i}^{\rm model}(\boldsymbol{\theta})
	}
	{\sigma_i}
	\right]^2 ,
\end{equation}
where \(S_{\nu,i}^{\rm obs}\) and \(\sigma_i\) are the observed flux density
and its uncertainty at frequency \(\nu_i\), respectively, and
\(S_{\nu,i}^{\rm model}\) is the model flux density evaluated at the same
frequency.
Uniform priors were adopted over physically motivated ranges for all free parameters. For the models containing a synchrotron component, the nonthermal spectral index was restricted to $-2<\alpha_{\rm NT}<1$. For the free--free absorption models, the turnover frequency was restricted to $0.01<\nu_{\rm t}<10$~GHz, and for the inhomogeneous FFA model the covering fraction was restricted to $0<f_{\rm cov}<1$. The thermal and nonthermal normalisation parameters were required to be positive, with upper bounds set sufficiently above the observed flux-density range; for B~691, the thermal normalisation was restricted to $0<A_{\rm T}<5$~mJy. Posterior sampling was performed with the affine-invariant ensemble sampler implemented in {\tt emcee}, using 40 walkers. The chains were allowed to run for up to $1.2\times10^{5}$ steps, with convergence assessed from the integrated autocorrelation time, $\tau$. Convergence was accepted when the chain length exceeded $20\tau$ for every fitted parameter and the estimated autocorrelation times changed by less than 1\% between successive checks. After convergence, the first $2\,\max(\tau)$ steps were discarded as burn-in, and the remaining chain was thinned by $\lfloor0.5\,\min(\tau)\rfloor$. Posterior parameter estimates were taken as the medians of the marginalised distributions, with uncertainties defined by the 16th and 84th percentiles.
For each source, we identified the model with the minimum BIC and calculated $\Delta\mathrm{BIC}=\mathrm{BIC}-\mathrm{BIC}_{\min}$. Following \citet{Kass1995} and \citet{Liddle2007},	models with $\Delta\mathrm{BIC}<2$ were regarded as statistically competitive, whereas $\Delta\mathrm{BIC}>10$ indicates strong evidence against the higher-BIC model. When multiple models satisfied $\Delta\mathrm{BIC}<2$, the model with the smallest relative residual rms was adopted for subsequent analysis as a reference model, without implying stronger statistical support	or a unique physical interpretation. The relative residual rms is defined as,
\begin{equation}
	{\rm rms}=\sqrt{\frac{1}{N}\sum_{i}\left(
		\frac{S_{\nu,i}^{\rm obs}-S_{\nu,i}^{\rm model}}
		{S_{\nu,i}^{\rm obs}}\right)^{2}},
\end{equation}
\pgfplotstableread[
col sep=comma
]{8HII_model_selection_BIC.csv}\ModelSel
\newcommand{\ModelStat}[1]{
	\pgfplotstablegetelem{#1}{BIC}\of\ModelSel%
	\pgfmathprintnumber[
	fixed,
	fixed zerofill,
	precision=2
	]{\pgfplotsretval}
	\,(
	\pgfplotstablegetelem{#1}{Delta_BIC}\of\ModelSel%
	\pgfmathprintnumber[
	fixed,
	fixed zerofill,
	precision=2
	]{\pgfplotsretval}
	;\,
	\pgfplotstablegetelem{#1}{Residual_RMS}\of\ModelSel%
	\pgfmathprintnumber[
	fixed,
	fixed zerofill,
	precision=3
	]{\pgfplotsretval}
	)
}

\newcommand{\ModelRow}[2]{%
	\pgfplotstablegetelem{#1}{Region}\of\ModelSel%
	\pgfplotsretval
	&
	\ModelStat{#1}
	&
	\pgfmathtruncatemacro{\rowB}{#1+1}%
	\ModelStat{\rowB}
	&
	\pgfmathtruncatemacro{\rowC}{#1+2}%
	\ModelStat{\rowC}
	&
	\pgfmathtruncatemacro{\rowD}{#1+3}%
	\ModelStat{\rowD}
	&
	#2
	\\
}

\begin{table*}[t]
	\centering
	
	\caption{Model comparison for the nine giant \ion{H}{ii} regions.}
	
	\label{tab:model_comparison_all_regions}
	
	\scriptsize
	\setlength{\tabcolsep}{2pt}
	\renewcommand{\arraystretch}{1.12}
	
	\resizebox{\textwidth}{!}{%
		\begin{tabular}{lccccc}
			\toprule
			
			Region &
			Classical thermal &
			Optically thin thermal and nonthermal &
			Homogeneous FFA &
			Inhomogeneous FFA &
			Adopted model \\
			
			\midrule
			
			\ModelRow{0}{Homogeneous FFA}       
			\ModelRow{4}{Inhomogeneous FFA}     
			\ModelRow{8}{Inhomogeneous FFA}    
			\ModelRow{12}{Inhomogeneous FFA}   
			\ModelRow{16}{Inhomogeneous FFA}   
			\ModelRow{20}{Inhomogeneous FFA}    
			\ModelRow{24}{Inhomogeneous FFA}    
			\ModelRow{28}{Inhomogeneous FFA}   
			\ModelRow{32}{Inhomogeneous FFA}    
			
			\bottomrule
		\end{tabular}%
	}
\tablefoot{For each model, the entries are given as
	${\rm BIC}\,(\Delta{\rm BIC};\,r_{\rm rms})$, where
	$\Delta{\rm BIC}$ is measured relative to the minimum-BIC
	model for each source and $r_{\rm rms}$ is the relative residual
	rms evaluated at the best-fitting parameters.}	
\end{table*}

\section{SED results}
\label{SEDResult}
Table~\ref{tab:model_comparison_all_regions} reports the BIC, corresponding $\Delta{\rm BIC}$ and residual rms values for all tested models. The homogeneous FFA model is adopted for NGC~588, while the inhomogeneous FFA model is adopted for NGC~604, NGC~595, NGC~592, IC~142, B~691, IC~131, IC~132, and IC~133. For NGC~588, NGC~604, and NGC~595, alternative models remain statistically competitive ($\Delta\mathrm{BIC}<2$), indicating that the adopted physical interpretations are not unique. Other statistically competitive models
	($\Delta\mathrm{BIC}<2$) include the optically thin
	thermal and nonthermal model and the inhomogeneous
	FFA model for NGC~588; the homogeneous FFA and
	classical thermal models for NGC~604; and the
	homogeneous FFA model for NGC~595. For these three \ion{H}{ii} regions, the adopted
	models were selected based on the minimum
	relative residual rms criterion among the
	statistically competitive models.

\pgfplotstableread[
col sep=comma
]{8HII_partial_covering_bestfit_params.csv}\HIIEight

\newcommand{\ParamErr}[5]{%
	\begingroup
	\pgfplotstablegetelem{#1}{#2}\of\HIIEight%
	\edef\ParameterMedian{\pgfplotsretval}%
	\pgfplotstablegetelem{#1}{#3}\of\HIIEight%
	\edef\ParameterErrMinus{\pgfplotsretval}%
	\pgfplotstablegetelem{#1}{#4}\of\HIIEight%
	\edef\ParameterErrPlus{\pgfplotsretval}%
	$\pgfmathprintnumber[
	fixed,
	precision=#5,
	fixed zerofill
	]{\ParameterMedian}
	^{+\pgfmathprintnumber[
		fixed,
		precision=#5,
		fixed zerofill
		]{\ParameterErrPlus}}
	_{-\pgfmathprintnumber[
		fixed,
		precision=#5,
		fixed zerofill
		]{\ParameterErrMinus}}$%
	\endgroup
}

\newcommand{\HIIParamRow}[2]{%
	\pgfplotstablegetelem{#1}{Region}\of\HIIEight%
	\pgfplotsretval
	& #2
	& \ParamErr{#1}
	{A_median}
	{A_err_minus}
	{A_err_plus}
	{2}
	& \ParamErr{#1}
	{B_median}
	{B_err_minus}
	{B_err_plus}
	{2}
	& \ParamErr{#1}
	{nu_t_median_GHz}
	{nu_t_err_minus_GHz}
	{nu_t_err_plus_GHz}
	{2}
	& \ParamErr{#1}
	{alpha_NT_median}
	{alpha_NT_err_minus}
	{alpha_NT_err_plus}
	{2}
	& \ParamErr{#1}
	{f_cov_median}
	{f_cov_err_minus}
	{f_cov_err_plus}
	{2}
	\\
}

\newcommand{\HIIClassicalRow}[2]{%
	\pgfplotstablegetelem{#1}{Region}\of\HIIEight%
	\pgfplotsretval

	& #2

	& --

	& \ParamErr{#1}
	{B_median}
	{B_err_minus}
	{B_err_plus}
	{2}

	& \ParamErr{#1}
	{nu_t_median_GHz}
	{nu_t_err_minus_GHz}
	{nu_t_err_plus_GHz}
	{2}

	& --

	& --
	\\
}
\newcommand{\HIIHomogeneousRow}[2]{%
	\pgfplotstablegetelem{#1}{Region}\of\HIIEight%
	\pgfplotsretval
	& #2
	& \ParamErr{#1}
	{A_median}
	{A_err_minus}
	{A_err_plus}
	{2}
	& \ParamErr{#1}
	{B_median}
	{B_err_minus}
	{B_err_plus}
	{2}
	& \ParamErr{#1}
	{nu_t_median_GHz}
	{nu_t_err_minus_GHz}
	{nu_t_err_plus_GHz}
	{2}
	& \ParamErr{#1}
	{alpha_NT_median}
	{alpha_NT_err_minus}
	{alpha_NT_err_plus}
	{2}
	& --
	\\
}

\begin{table*}[t]
	\centering
	\caption{Posterior estimates of the free parameters for the adopted models of the nine \ion{H}{ii} regions. Values are the posterior medians with 16th--84th percentile uncertainties.}
	\label{tab:9hii_free_params}
	\setlength{\tabcolsep}{4pt}
	\renewcommand{\arraystretch}{1.15}
	\begin{tabular}{llccccc}
		\toprule
		Region
		& Adopted model
		& $A_{\rm NT}$ (mJy)
		& $A_{\rm T}$ (mJy)
		& $\nu_{\rm t}$ (GHz)
		& $\alpha_{\rm NT}$
		& $f_{\rm cov}$ \\
		
		\midrule
\HIIHomogeneousRow{0}{Homogeneous FFA} 
\HIIParamRow{1}{Inhomogeneous FFA}     
\HIIParamRow{2}{Inhomogeneous FFA}     
\HIIParamRow{3}{Inhomogeneous FFA}     
\HIIParamRow{4}{Inhomogeneous FFA}     
\HIIParamRow{5}{Inhomogeneous FFA}     
\HIIParamRow{6}{Inhomogeneous FFA}     
\HIIParamRow{7}{Inhomogeneous FFA}     
\HIIParamRow{8}{Inhomogeneous FFA}     
		\bottomrule
	\end{tabular}
	
\end{table*}

The posterior median values of the free parameters for the nine
 regions are listed in Table~\ref{tab:9hii_free_params}. The fitted parameters quantify the relative strengths of the thermal and
nonthermal components, the characteristic turnover frequency, the
synchrotron spectral slope, and the free--free absorption properties. The turnover
frequencies span a broad range, showing that the opacity of the ionised
medium differs substantially from region to region. The largest fitted values of \(\nu_{\rm t}\) are found for IC~132 and IC~133, consistent with stronger free--free opacity extending to higher frequencies than in the other regions \citep{J}.

\begin{figure*}[t]
	\centering
			\begin{subfigure}[t]{0.32\textwidth}
			\centering
			\includegraphics[width=\textwidth]{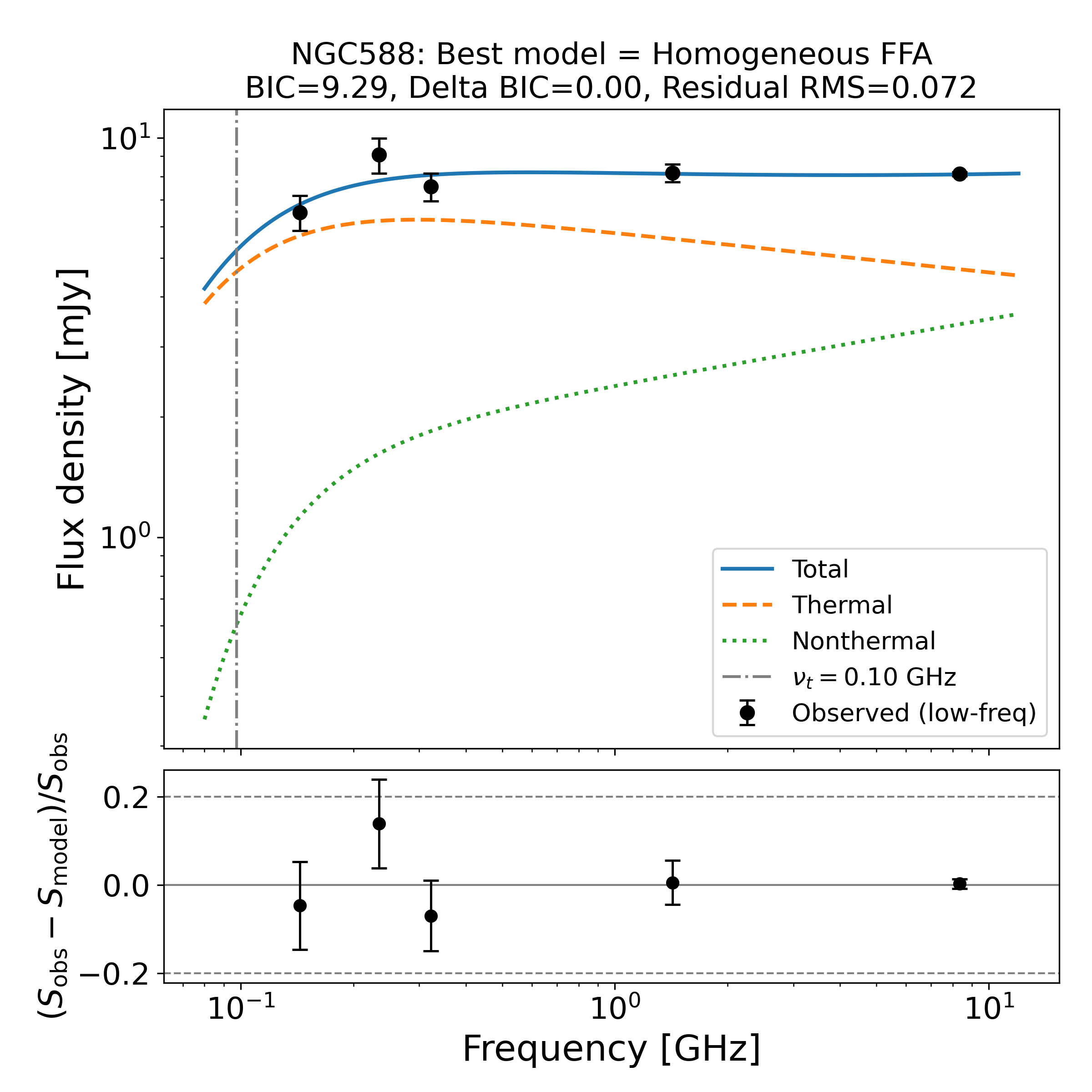}
			\caption{NGC~588}
			\label{fig:sed_ngc588}
		\end{subfigure}
	\begin{subfigure}[t]{0.32\textwidth}
		\centering
		\includegraphics[width=\textwidth]{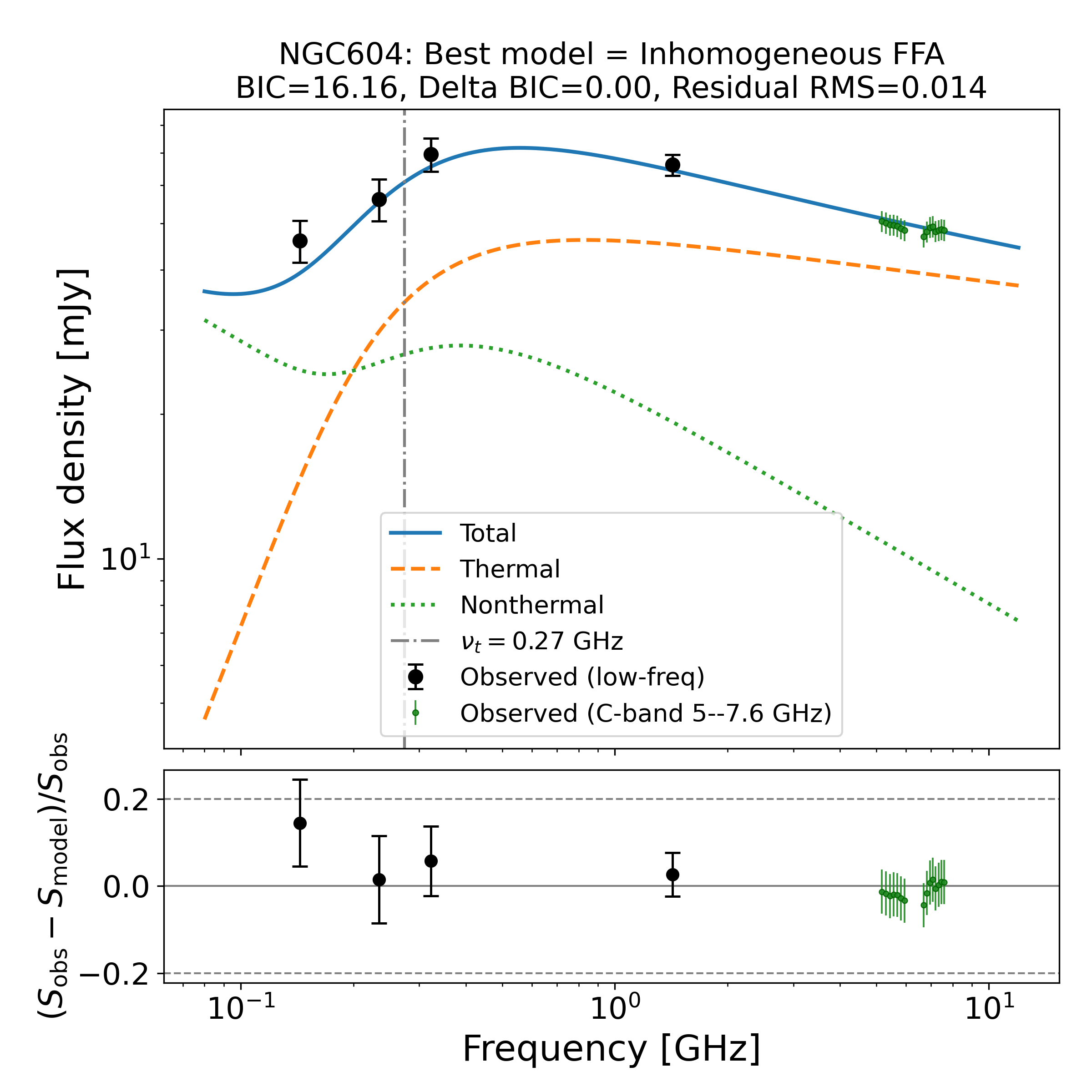}
		\caption{NGC~604}
		\label{fig:sed_ngc604}
	\end{subfigure}\hfill
	\begin{subfigure}[t]{0.32\textwidth}
		\centering
		\includegraphics[width=\textwidth]{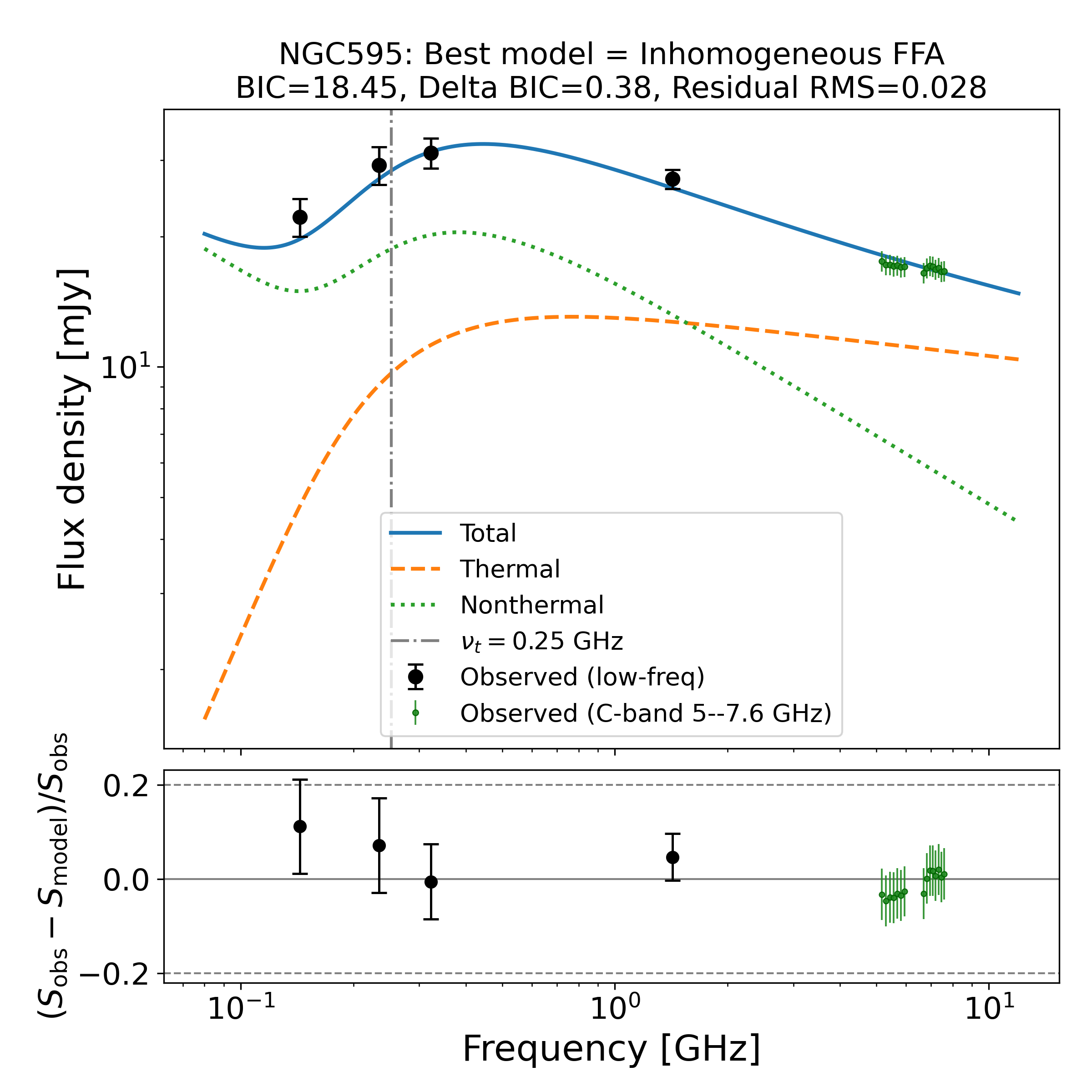}
		\caption{NGC~595}
		\label{fig:sed_ngc595}
	\end{subfigure}\hfill
	
	\vspace{0.6em}

	\begin{subfigure}[t]{0.32\textwidth}
		\centering
		\includegraphics[width=\textwidth]{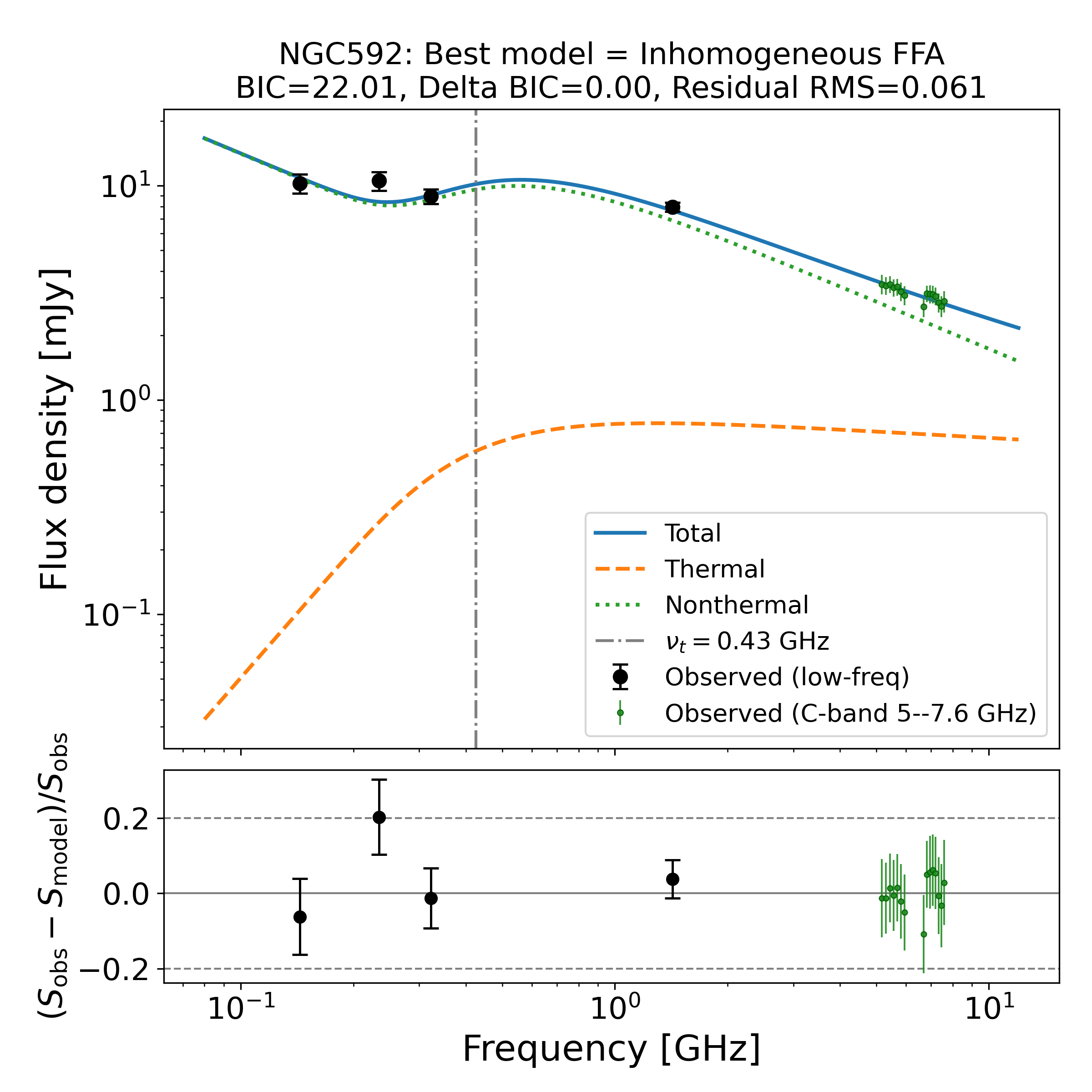}
		\caption{NGC~592}
		\label{fig:sed_ngc592}
	\end{subfigure}\hfill
	\begin{subfigure}[t]{0.32\textwidth}
		\centering
		\includegraphics[width=\textwidth]{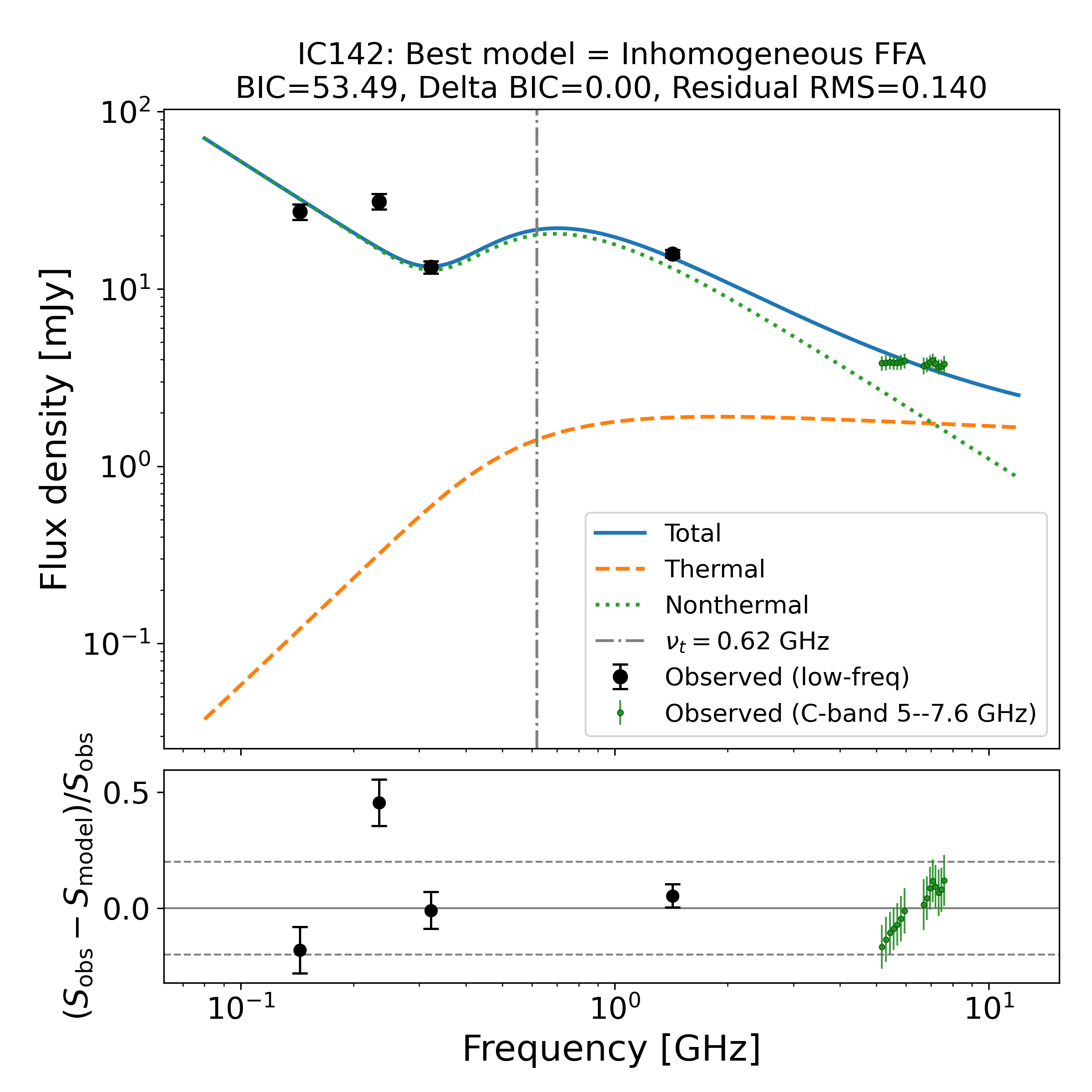}
		\caption{IC~142}
		\label{fig:sed_ic142}
	\end{subfigure}\hfill
	\begin{subfigure}[t]{0.32\textwidth}
		\centering
		\includegraphics[width=\textwidth]{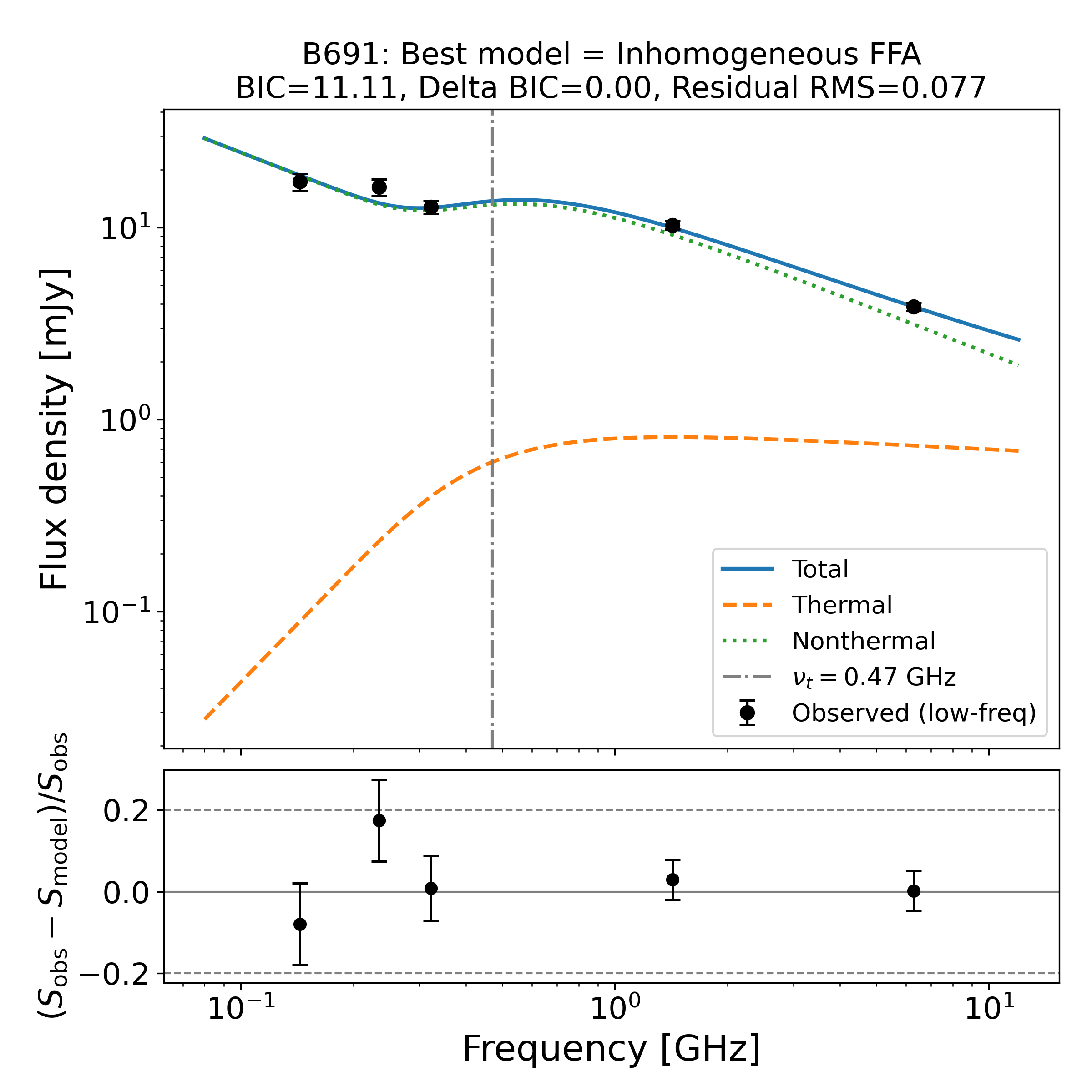}
		\caption{B~691}
		\label{fig:sed_b691}
	\end{subfigure}
	
	\vspace{0.6em}
	
	\begin{subfigure}[t]{0.32\textwidth}
		\centering
		\includegraphics[width=\textwidth]{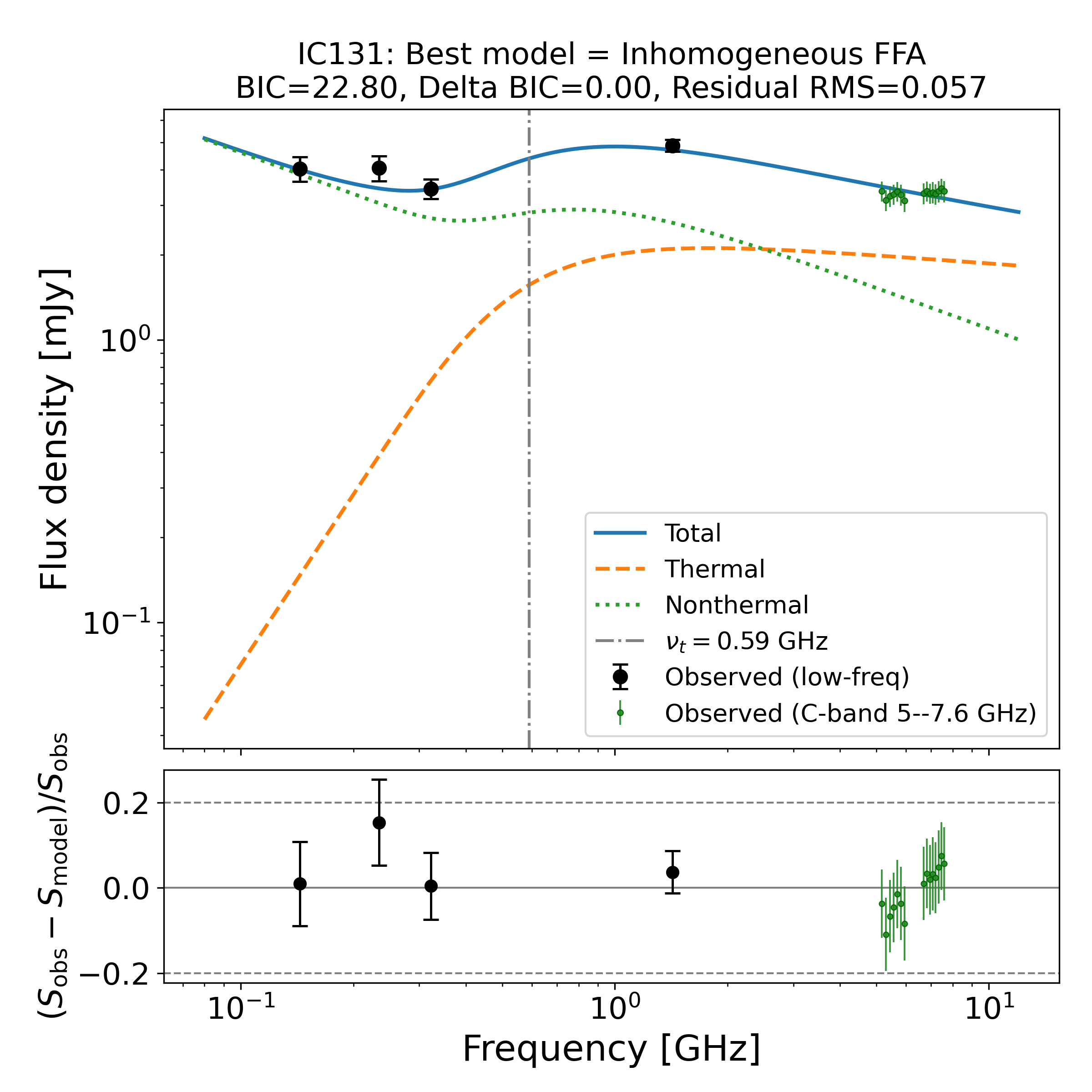}
		\caption{IC~131}
		\label{fig:sed_ic131}
	\end{subfigure}\hfill
	\begin{subfigure}[t]{0.32\textwidth}
		\centering
		\includegraphics[width=\textwidth]{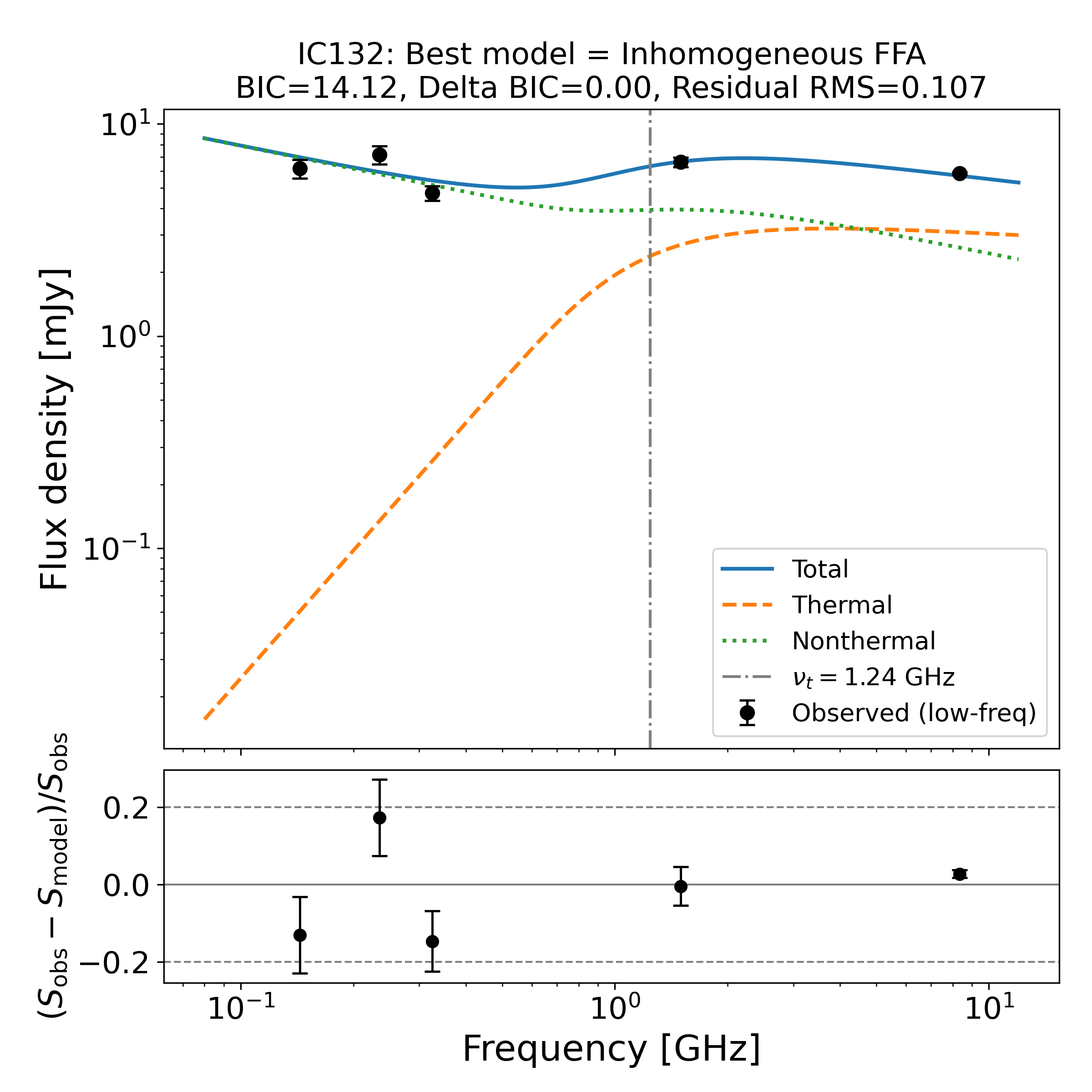}
		\caption{IC~132}
		\label{fig:sed_ic132}
	\end{subfigure}\hfill
	\begin{subfigure}[t]{0.32\textwidth}
		\centering
		\includegraphics[width=\textwidth]{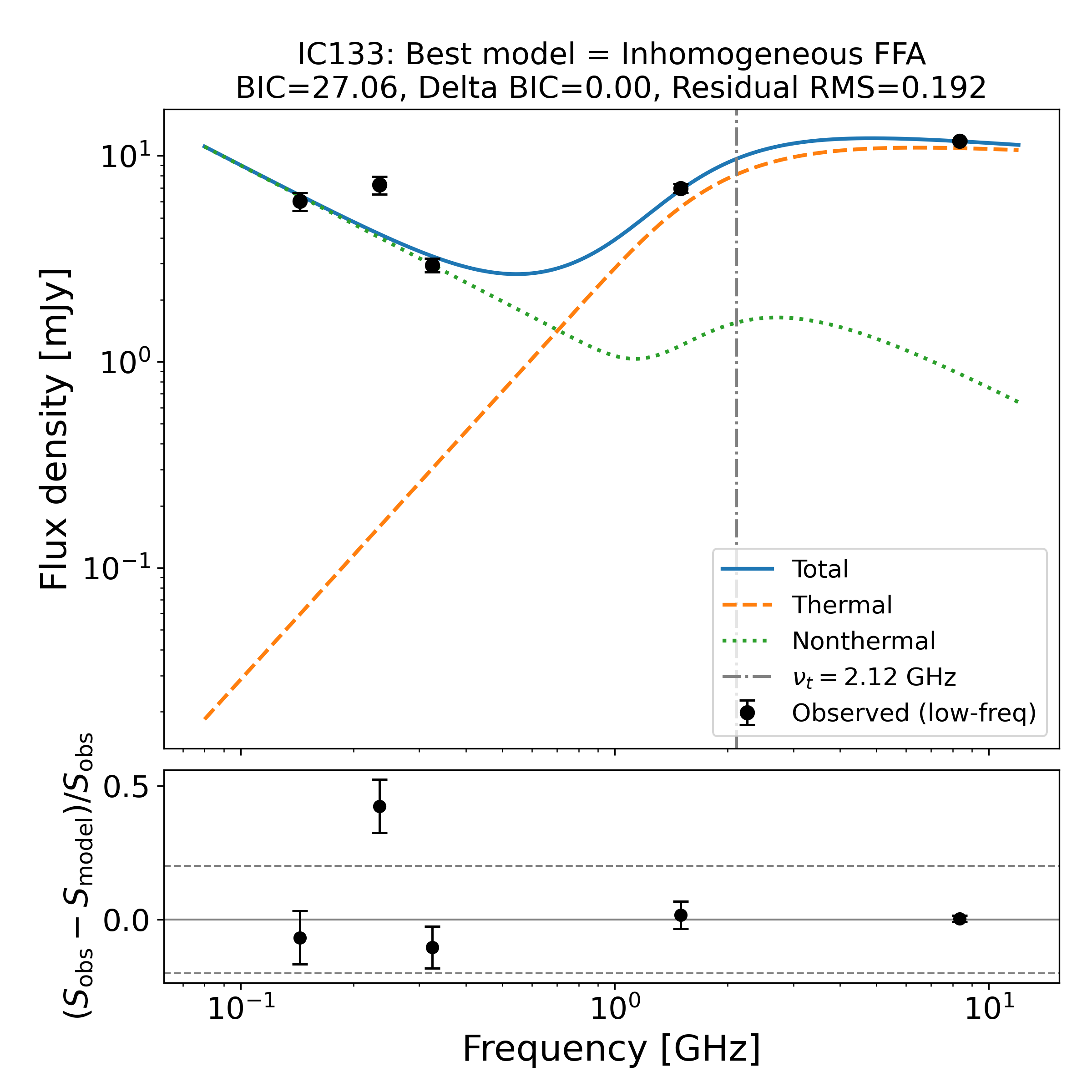}
		\caption{IC133}
		\label{fig:sed_ic133}
	\end{subfigure}
	
	\caption{Radio spectral energy distributions (SEDs) of the nine \ion{H}{ii} regions with the adopted MCMC models. Black points show the measured flux densities. The solid curve shows the total model, while the dashed and dotted curves show the thermal free--free and nonthermal synchrotron components, respectively. The vertical dash-dotted line marks the fitted turnover frequency, $\nu_{\rm t}$, where applicable. The lower panels show the relative residuals with their uncertainties.}
	\label{fig:sed_all}
\end{figure*}

The fitted $\alpha_{\rm NT}$ values describe the intrinsic synchrotron
component before free--free attenuation. At frequencies where
free--free absorption is important, the observed synchrotron spectrum
is expected to become flatter or inverted. 
The fitted SEDs and residuals provide a consistency check on the adopted modelling framework. As shown in Fig.~\ref{fig:sed_all}, the adopted models reproduce the main spectral features of the full sample, including the low-frequency curvature and the flux suppression seen in several regions. In the giant \ion{H}{ii} regions with fitted homogeneous FFA, the synchrotron emission is suppressed partially depending on the covering factor.

The lower panels of Fig.~\ref{fig:sed_all} show the relative residuals, defined at each observing frequency as
\[
R_{\nu} =
\frac{S_{\nu,\mathrm{obs}}-S_{\nu,\mathrm{model}}}
{S_{\nu,\mathrm{obs}}}.
\]

\begin{figure*}[t]
	\centering

	\subfloat[NGC588]{\includegraphics[width=0.32\textwidth]{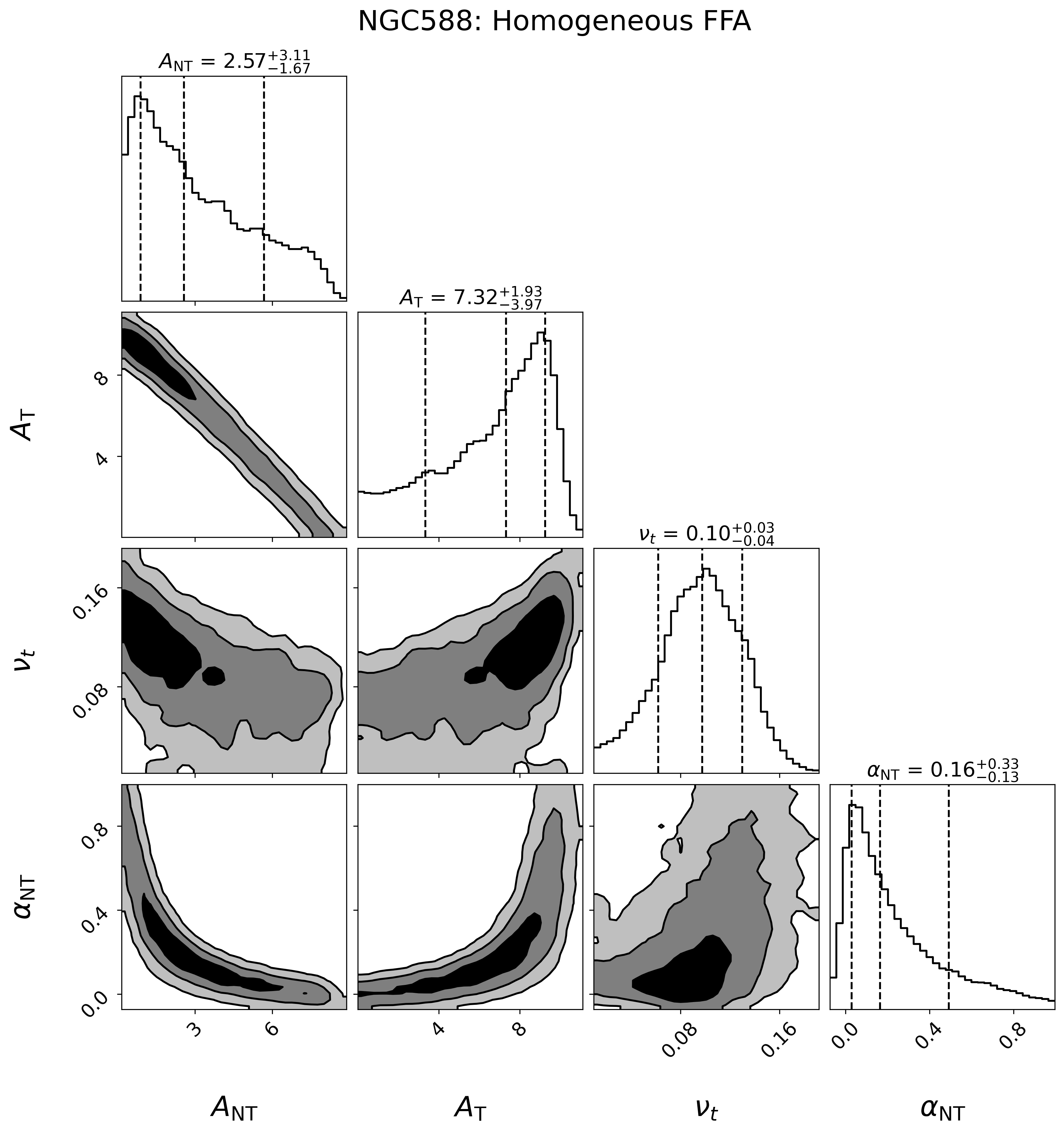}}\hfill
	\subfloat[NGC604]{\includegraphics[width=0.32\textwidth]{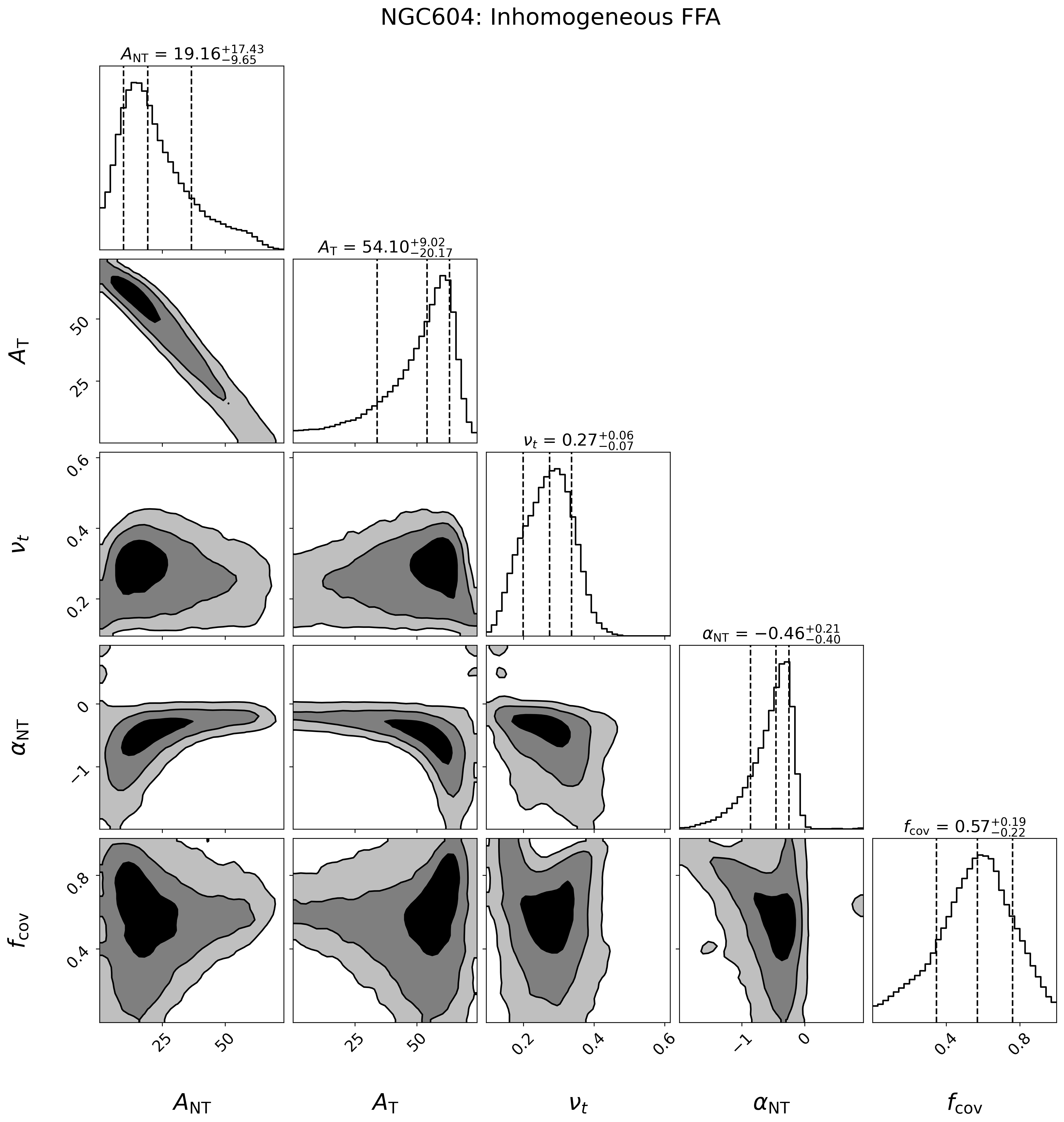}}\hfill
	\subfloat[NGC595]{\includegraphics[width=0.32\textwidth]{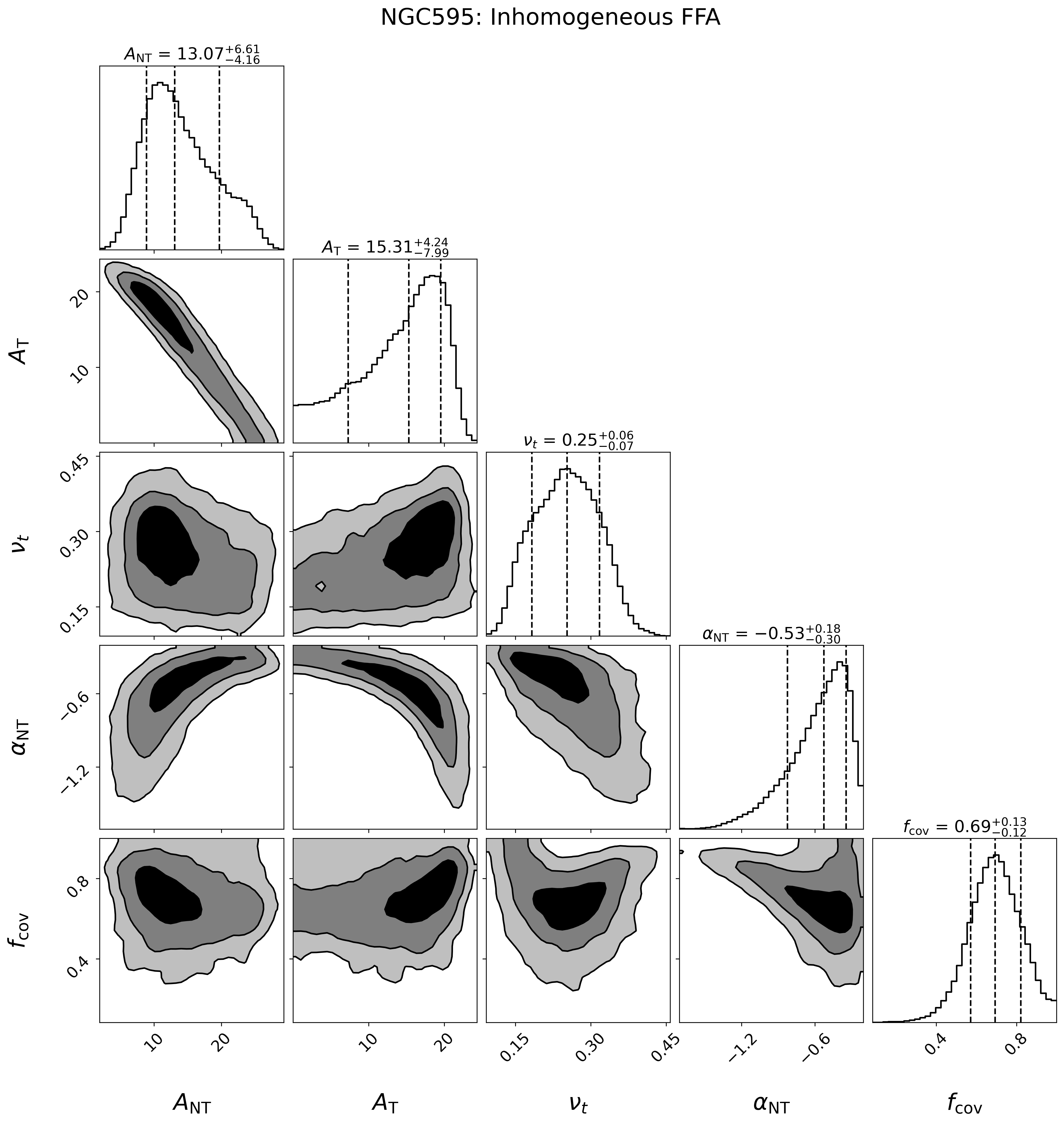}}\\[2mm]

	\subfloat[NGC592]{\includegraphics[width=0.32\textwidth]{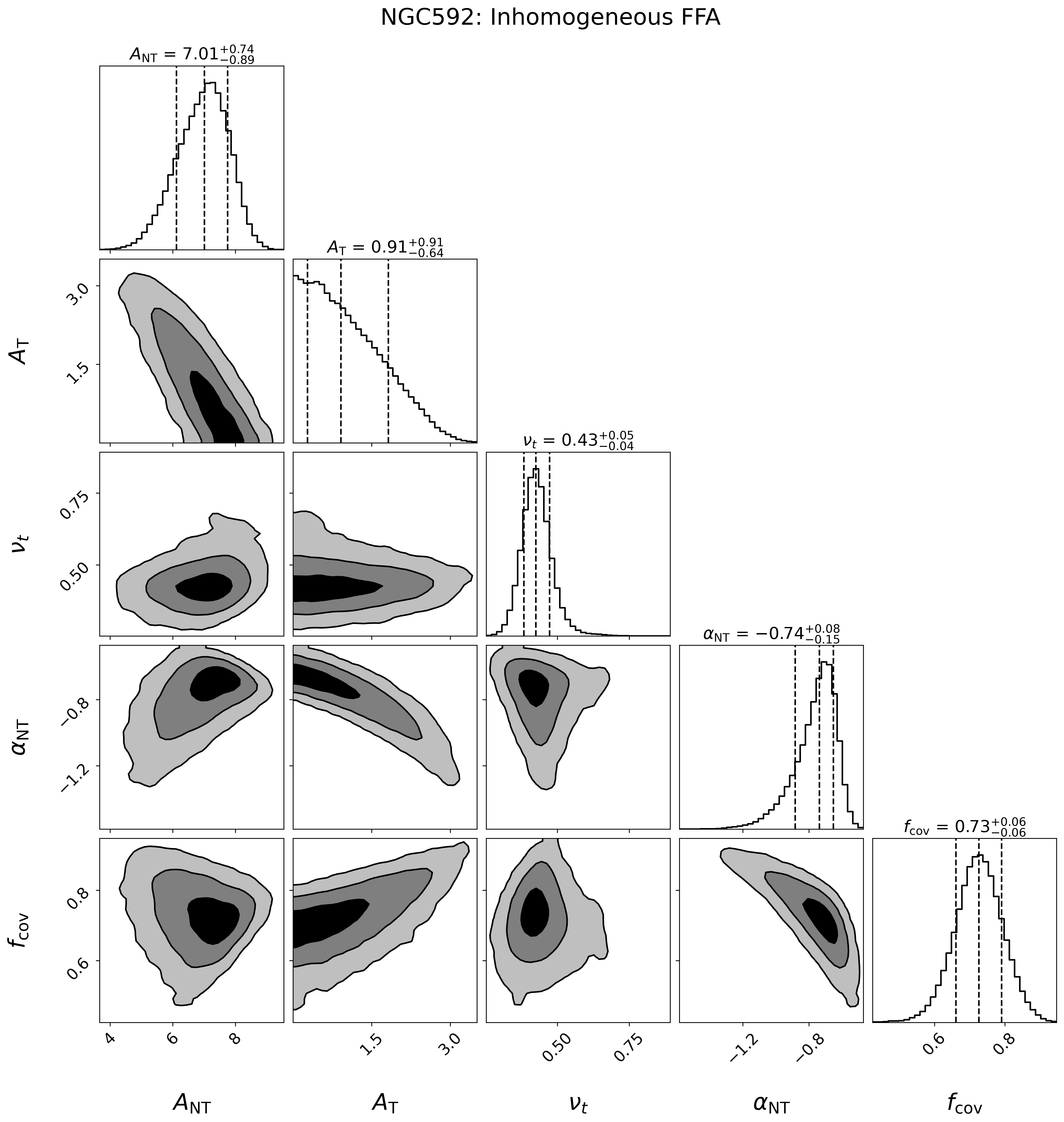}}\hfill
	\subfloat[IC142]{\includegraphics[width=0.32\textwidth]{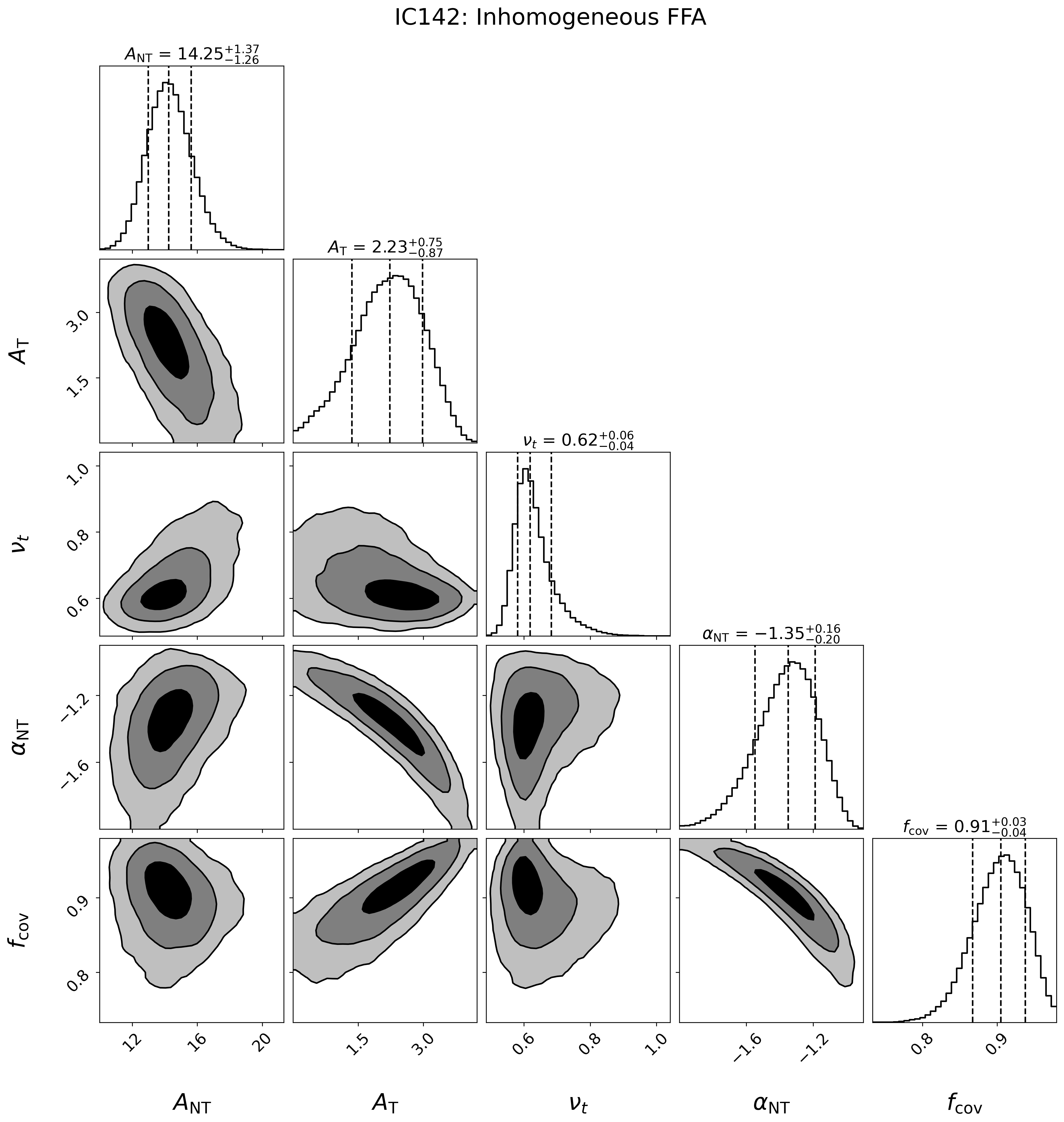}}\hfill
	\subfloat[B691]{\includegraphics[width=0.32\textwidth]{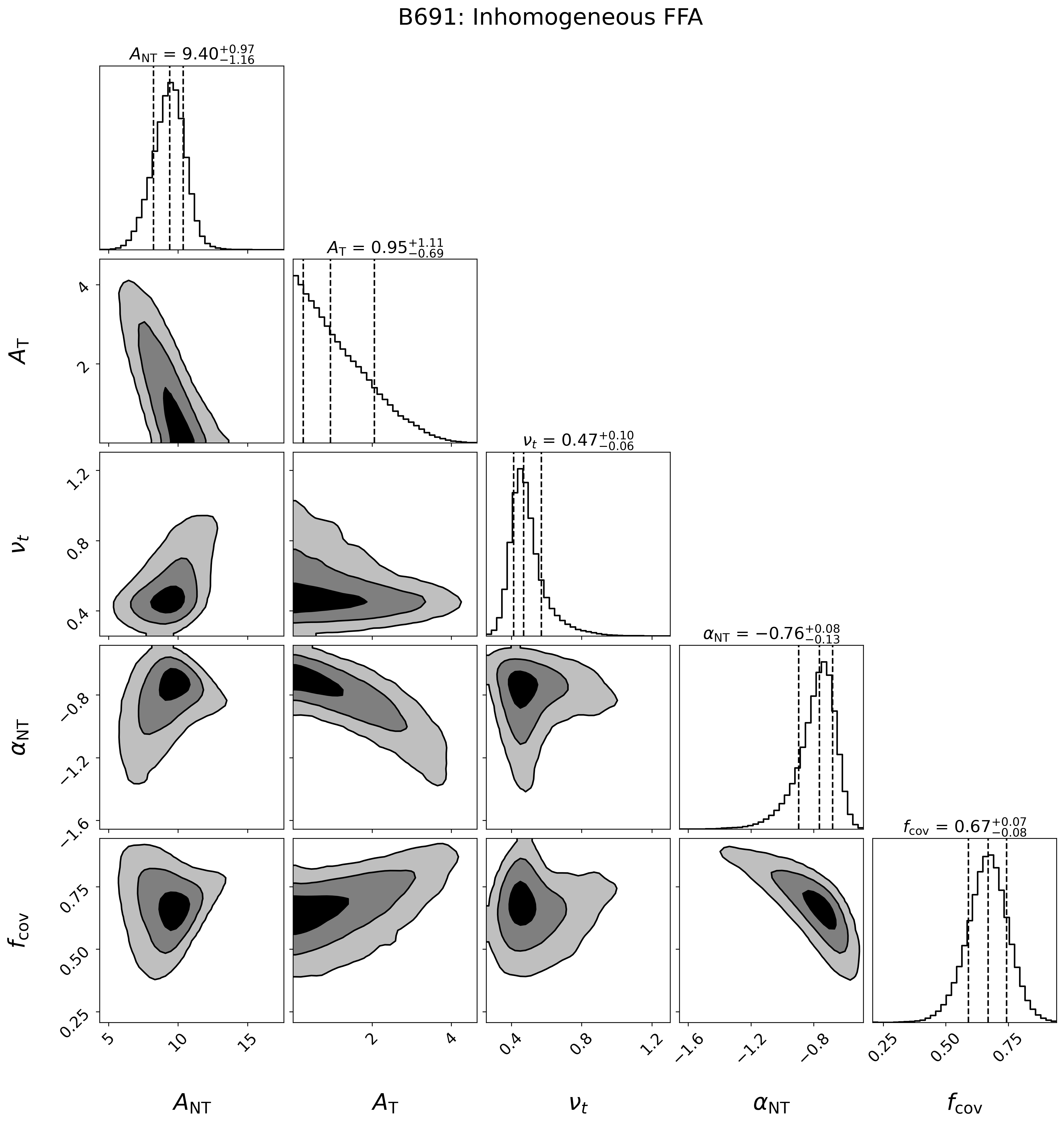}}\\[2mm]

	\subfloat[IC131]{\includegraphics[width=0.32\textwidth]{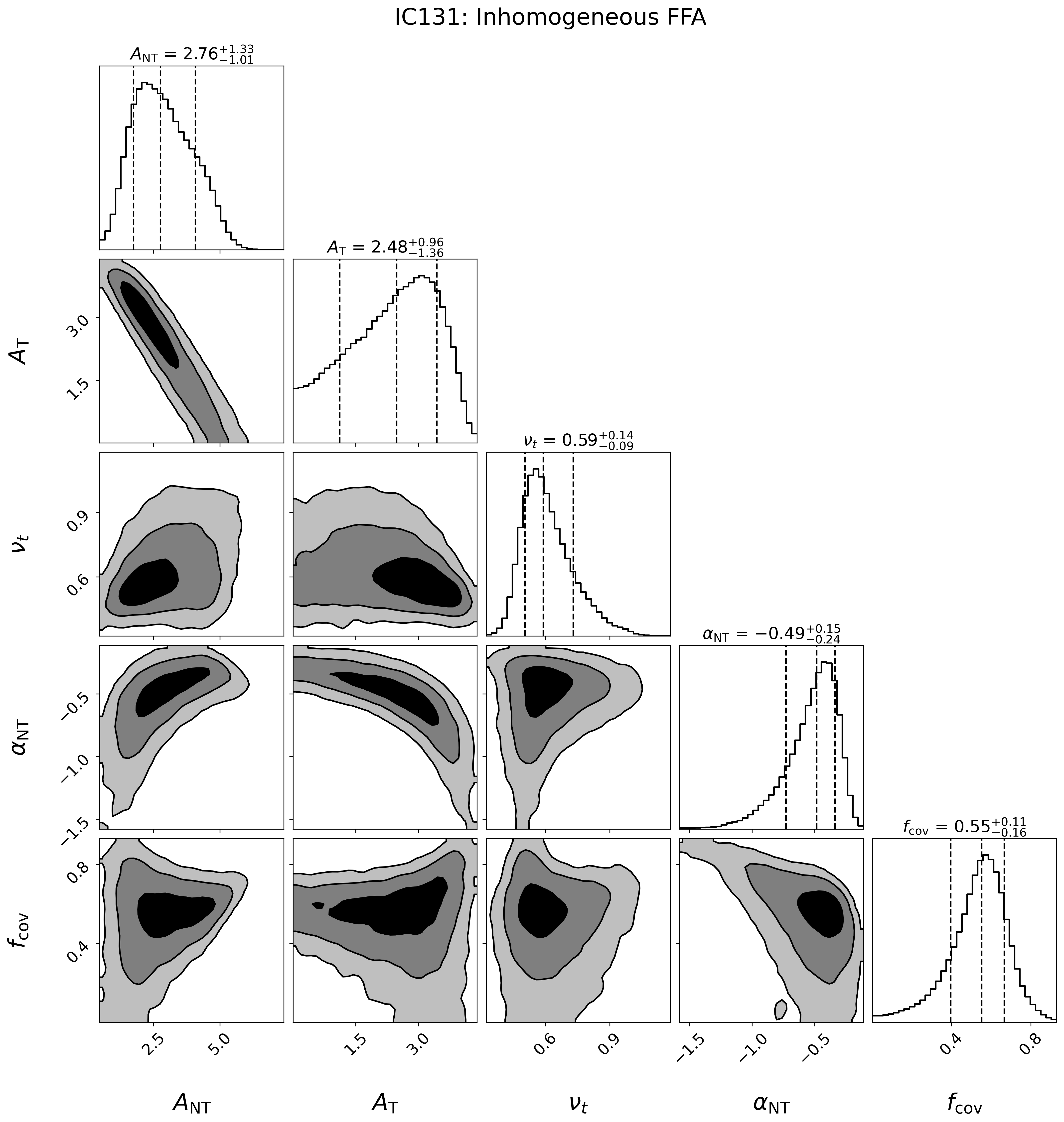}}\hfill
	\subfloat[IC~132]{\includegraphics[width=0.32\textwidth]{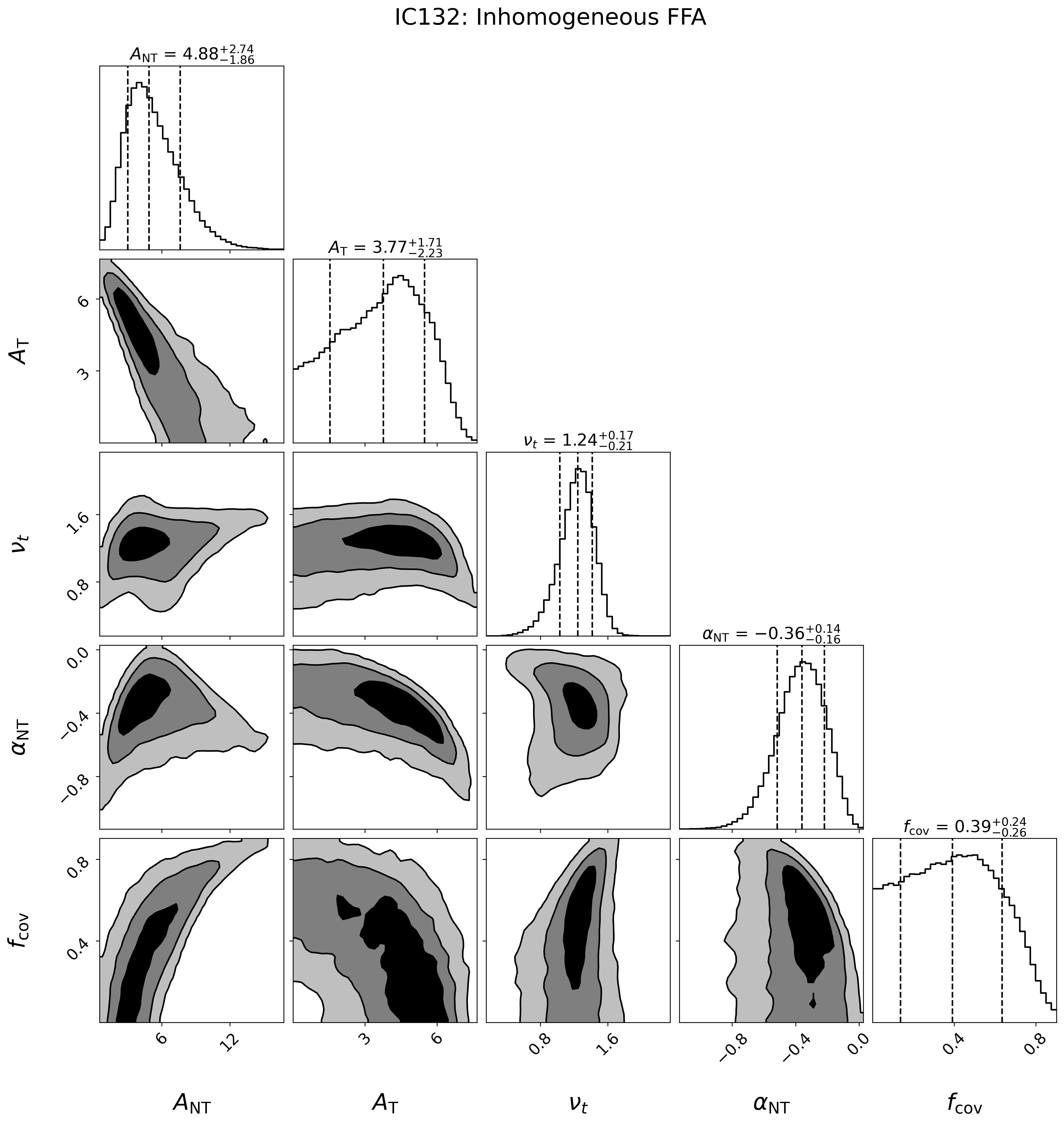}}\hfill
	\subfloat[IC~133]{\includegraphics[width=0.32\textwidth]{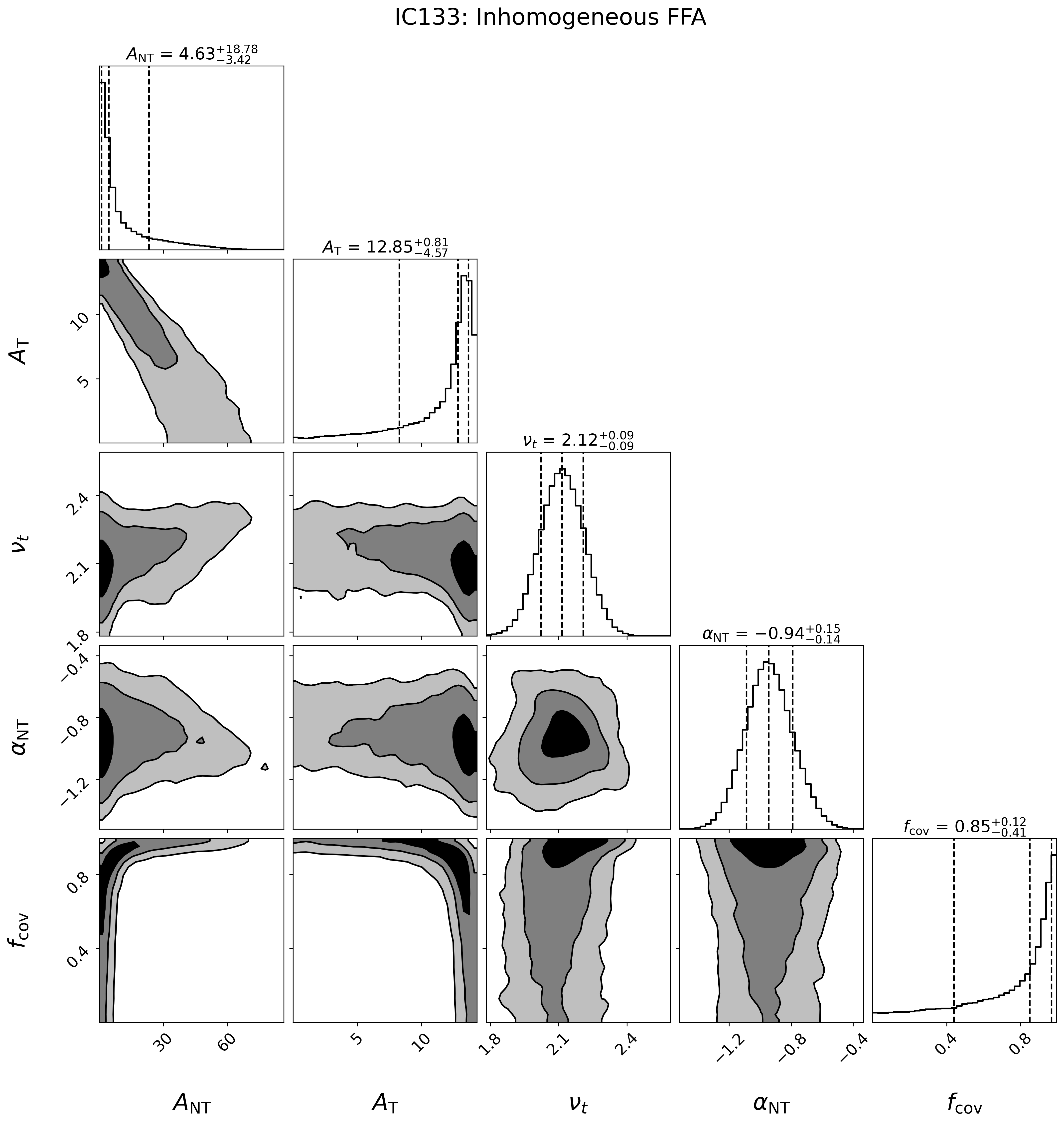}}
	
\caption{Corner plots of the marginalised posterior distributions of the fitted SED parameters, with median values indicated by reference lines. NGC~588 is fitted with the homogeneous FFA model, and the other eight regions with the inhomogeneous FFA model.}

	\label{fig:corner_all}
\end{figure*}

The uncertainty in the relative residual is
\[
\sigma(R_{\nu}) =
\frac{\sigma_{\nu,\mathrm{obs}}}
{S_{\nu,\mathrm{obs}}},
\]
where \(S_{\nu,\mathrm{obs}}\), \(S_{\nu,\mathrm{model}}\), and
\(\sigma_{\nu,\mathrm{obs}}\) are the observed flux density, model
flux density, and observational uncertainty, respectively. Positive
residuals indicate that the observed flux density exceeds the model
prediction, whereas negative residuals indicate that the model
overpredicts the observed flux density.
The relative residuals are generally centred around zero and mostly
satisfy \(\lvert R_{\nu}\rvert \lesssim 0.2\), indicating that the
model flux densities generally differ from the observations by less
than approximately 20\% of the observed flux density. No obvious
systematic trend is present across the sampled frequency range. The
largest deviations occur at some low-frequency data points,
particularly near 235~MHz. These deviations may
partly reflect the lower surface-brightness sensitivity and larger
uncertainties of the 235~MHz observations. They may also indicate
that the internal structure of the absorbing medium is more complex
than can be represented by a single effective turnover frequency and
covering fraction.
The posterior distributions shown in Fig.~\ref{fig:corner_all} illustrate the parameter constraints and covariances of the adopted models, whose posterior medians and 16th--84th percentile uncertainties are reported in Table~\ref{tab:9hii_free_params}.

\section{Discussion}\label{Dis}
The adopted SED models reveal substantial source-to-source variation in free--free opacity and absorption geometry. In the following subsections, we examine the fitted optical depths, thermal fractions, and their relation to the inferred synchrotron emission before considering possible implications for integrated low-frequency galaxy spectra.

\subsection{Free--free optical depth}
\label{subsec:free-free-optical-depth}

The free--free optical depth was derived from the posterior samples of the turnover frequency using $\tau_{\rm ff}(\nu)=(\nu/\nu_{\rm t})^{-2.1}$. The posterior median optical depths and their 16th--84th percentile uncertainties were then evaluated at the relevant radio frequencies. The resulting values therefore propagate the uncertainty in $\nu_{\rm t}$ within the adopted SED model and are reported in Table~\ref{tab:tau_8hii_regions}.
As expected from the adopted free--free opacity law, $\tau_{\rm ff}$ decreases rapidly with increasing frequency. IC~132 and IC~133 lie toward the high-opacity end of the sample at low frequencies, while the fitted optical depths are substantially smaller at GHz frequencies for most regions. The differences in $\tau_{\rm ff}$ therefore reflect considerable source-to-source variation in the effective ionised-gas opacity inferred from the radio SEDs.

\pgfplotstableread[
col sep=comma
]{8HII_tau_reference_frequencies.csv}\TauRefTable

\newcommand{\TauRefErr}[5]{
	\begingroup
	\pgfplotstablegetelem{#1}{#2}\of\TauRefTable
	\edef\TauMedian{\pgfplotsretval}
	\pgfplotstablegetelem{#1}{#3}\of\TauRefTable
	\edef\TauMinus{\pgfplotsretval}
	\pgfplotstablegetelem{#1}{#4}\of\TauRefTable
	\edef\TauPlus{\pgfplotsretval}
	$\pgfmathprintnumber[
	fixed,
	precision=#5,
	fixed zerofill
	]{\TauMedian}
	^{+\pgfmathprintnumber[
		fixed,
		precision=#5,
		fixed zerofill
		]{\TauPlus}}
	_{-\pgfmathprintnumber[
		fixed,
		precision=#5,
		fixed zerofill
		]{\TauMinus}}$
	\endgroup
}

\newcommand{\TauSourceRow}[1]{
	\pgfplotstablegetelem{#1}{Region}\of\TauRefTable%
	\pgfplotsretval
	&
	\TauRefErr{#1}
	{tau_144_median}
	{tau_144_err_minus}
	{tau_144_err_plus}
	{2}
	&
	\TauRefErr{#1}
	{tau_235_median}
	{tau_235_err_minus}
	{tau_235_err_plus}
	{2}
	&
	\TauRefErr{#1}
	{tau_325_median}
	{tau_325_err_minus}
	{tau_325_err_plus}
	{2}
	&
	\TauRefErr{#1}
	{tau_1500_median}
	{tau_1500_err_minus}
	{tau_1500_err_plus}
	{3}
	&
	\TauRefErr{#1}
	{tau_high_median}
	{tau_high_err_minus}
	{tau_high_err_plus}
	{4}
	\\
}

\begin{table*}[t]
	\centering
	
	\caption{
			Free--free optical depths,
			$\tau_{\rm ff}(\nu)=(\nu/\nu_{\rm t})^{-2.1}$,
			for the nine giant \ion{H}{ii} regions.
			Values are posterior medians with 16th--84th percentile
			uncertainties.}
	
	\label{tab:tau_8hii_regions}
	
	\setlength{\tabcolsep}{5pt}
	\renewcommand{\arraystretch}{1.15}
	
	\begin{tabular}{lccccc}
		
		\toprule
		
		Region &
		144~MHz &
		235~MHz &
		325~MHz &
		1.5~GHz &
		6.3/8.3~GHz \\
		
		\midrule
		
		\TauSourceRow{0}  
		\TauSourceRow{1}   
		\TauSourceRow{2}  
		\TauSourceRow{3}  
		\TauSourceRow{4} 
		\TauSourceRow{5}  
		\TauSourceRow{6}  
		\TauSourceRow{7}   
		\TauSourceRow{8}  
		
		\bottomrule
		
	\end{tabular}
	
\end{table*}

The right panel of Fig.~\ref{fig:tau-combined} compares $f_{\rm cov}$ with $\tau_{\rm ff}(144\,\mathrm{MHz})$ for the eight regions described by the inhomogeneous FFA model. No simple monotonic relation is apparent. In particular, regions with similarly large optical depths can have substantially different covering fractions, illustrating that the two fitted quantities describe different aspects of the absorption: $\tau_{\rm ff}$ characterises the opacity along covered lines of sight, whereas $f_{\rm cov}$ describes the fraction of the synchrotron-emitting region affected by that opacity. Given that both quantities are inferred from the same SED fits, this comparison is interpreted qualitatively.
\subsection{Thermal fraction and its dependencies}
\label{subsec:thermal-fraction-dependencies}
\begin{figure*}[t]
	\centering
	
	\begin{subfigure}[t]{0.48\textwidth}
		\centering
		\includegraphics[width=\textwidth]
		{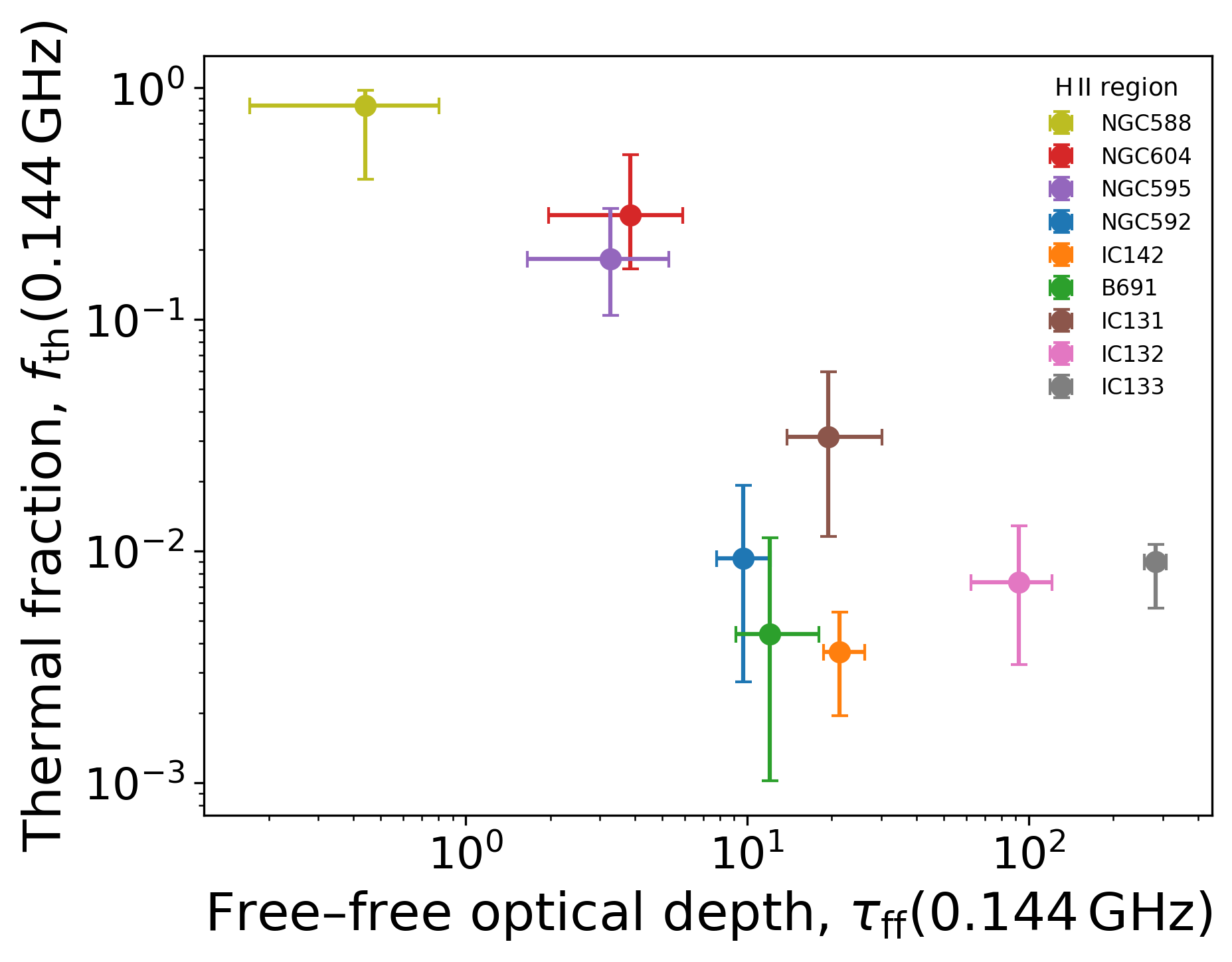}
		
		\label{fig:fth-vs-tau}
	\end{subfigure}
	\hfill
	\begin{subfigure}[t]{0.48\textwidth}
		\centering
		\includegraphics[width=\textwidth]
		{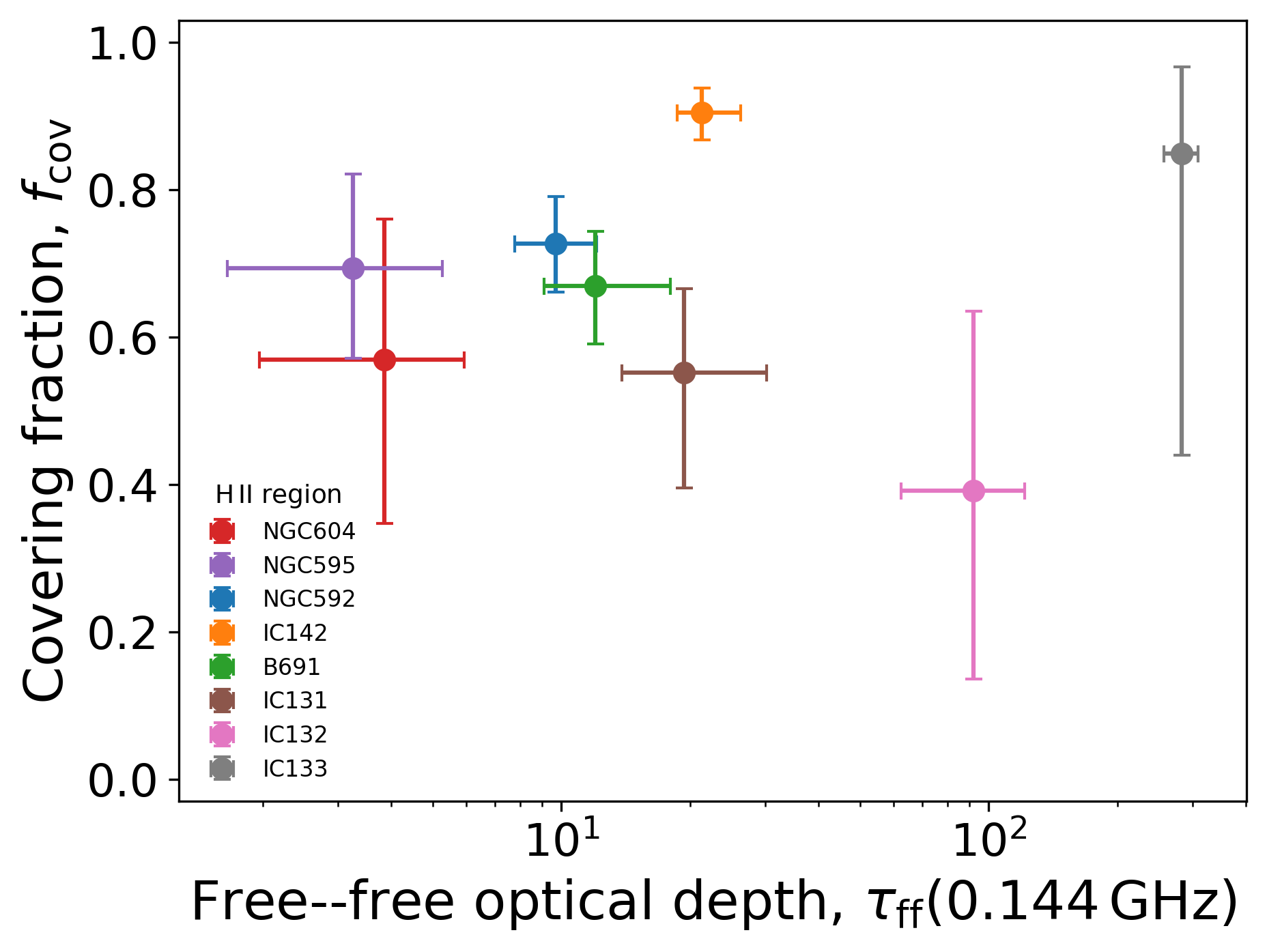}
		
		\label{fig:fcov-vs-tau}
	\end{subfigure}
\caption{Relations between the fitted free--free optical depth and the thermal and covering fractions. Left: $f_{\rm th}(144\,\mathrm{MHz})$ versus $\tau_{\rm ff}(144\,\mathrm{MHz})$ for the nine regions. Right: $f_{\rm cov}$ versus $\tau_{\rm ff}(144\,\mathrm{MHz})$ for the eight regions described by the inhomogeneous FFA model. Error bars indicate the 16th--84th percentile uncertainties.}
	
	\label{fig:tau-combined}
\end{figure*}

The thermal and nonthermal flux components derived from the adopted models are provided in Appendix~\ref{app:flux_components}, while the corresponding thermal fractions are listed in Table~\ref{tab:thermal_fraction_8hii}. These quantities are posterior medians with 16th--84th percentile uncertainties and are evaluated from the posterior-derived
thermal and total flux components at the same reference frequencies as Table~\ref{tab:tau_8hii_regions}. The first four columns correspond to 144, 235, and
325~MHz and 1.5~GHz. The final thermal-fraction column is evaluated at 8.3~GHz for NGC~588, IC~132, and IC~133, and at 6.3~GHz for the remaining regions. For the five regions with valid C-band coverage, the 6.3~GHz value is a posterior model evaluation within the C-band frequency range rather than the broadband 6.3~GHz measurement. The emergent thermal fraction varies substantially among the regions and generally decreases toward lower frequencies as free--free opacity becomes increasingly important. The left panel of Fig.~\ref{fig:tau-combined} shows that the emergent thermal fraction at 144~MHz tends to decrease as $\tau_{\rm ff}(144\,\mathrm{MHz})$ increases. This behaviour is partly expected from the adopted absorption models, because increasing free--free opacity modifies the emergent thermal and synchrotron components at the same frequency. The relation should therefore not be interpreted as an independent correlation or as evidence that intrinsically more opaque regions produce less thermal emission; rather, it illustrates how the fitted opacity modifies the observable low-frequency SED.

\pgfplotstableread[
col sep=comma
]{8HII_fth_reference_frequencies.csv}\FthRefTable

\newcommand{\FthErr}[3]{
	\begingroup
	\pgfplotstablegetelem{#1}{fth_#2_median}\of\FthRefTable%
	\edef\FthMed{\pgfplotsretval}
	\pgfplotstablegetelem{#1}{fth_#2_err_minus}\of\FthRefTable%
	\edef\FthMinus{\pgfplotsretval}
	\pgfplotstablegetelem{#1}{fth_#2_err_plus}\of\FthRefTable%
	\edef\FthPlus{\pgfplotsretval}
	$\pgfmathprintnumber[
	fixed,
	precision=#3,
	fixed zerofill
	]{\FthMed}
	^{+\pgfmathprintnumber[
		fixed,
		precision=#3,
		fixed zerofill
		]{\FthPlus}}
	_{-\pgfmathprintnumber[
		fixed,
		precision=#3,
		fixed zerofill
		]{\FthMinus}}$
	\endgroup
}

\begin{table*}[t]
	
	\centering
	
	\caption{Thermal fraction,
			$f_{\rm th}=S_{\rm th}/S_{\rm tot}$,
			for the nine giant \ion{H}{ii} regions.
			}
	
	\label{tab:thermal_fraction_8hii}
	
	\setlength{\tabcolsep}{5pt}
	\renewcommand{\arraystretch}{1.15}
	
	\begin{tabular}{lcccccc}
		
		\toprule
		
		Region &
		144~MHz &
		235~MHz &
		325~MHz &
		1.5~GHz &
		6.3/8.3~GHz &
		$\nu_{\rm high}$ (GHz) \\
		
		\midrule

		NGC~588 &
		\FthErr{0}{144}{2} &
		\FthErr{0}{235}{2} &
		\FthErr{0}{325}{2} &
		\FthErr{0}{1500}{2} &
		\FthErr{0}{high}{2} &
		8.3 \\

		NGC~604 &
		\FthErr{1}{144}{2} &
		\FthErr{1}{235}{2} &
		\FthErr{1}{325}{2} &
		\FthErr{1}{1500}{2} &
		\FthErr{1}{high}{2} &
		6.3 \\

		NGC~595 &
		\FthErr{2}{144}{2} &
		\FthErr{2}{235}{2} &
		\FthErr{2}{325}{2} &
		\FthErr{2}{1500}{2} &
		\FthErr{2}{high}{2} &
		6.3 \\

		NGC~592 &
		\FthErr{3}{144}{2} &
		\FthErr{3}{235}{2} &
		\FthErr{3}{325}{2} &
		\FthErr{3}{1500}{2} &
		\FthErr{3}{high}{2} &
		6.3 \\

		IC~142 &
		\FthErr{4}{144}{2} &
		\FthErr{4}{235}{2} &
		\FthErr{4}{325}{2} &
		\FthErr{4}{1500}{2} &
		\FthErr{4}{high}{2} &
		6.3 \\

		B~691 &
		\FthErr{5}{144}{2} &
		\FthErr{5}{235}{2} &
		\FthErr{5}{325}{2} &
		\FthErr{5}{1500}{2} &
		\FthErr{5}{high}{2} &
		6.3 \\

		IC~131 &
		\FthErr{6}{144}{2} &
		\FthErr{6}{235}{2} &
		\FthErr{6}{325}{2} &
		\FthErr{6}{1500}{2} &
		\FthErr{6}{high}{2} &
		6.3 \\

		IC~132 &
		\FthErr{7}{144}{2} &
		\FthErr{7}{235}{2} &
		\FthErr{7}{325}{2} &
		\FthErr{7}{1500}{2} &
		\FthErr{7}{high}{2} &
		8.3 \\

		IC~133 &
		\FthErr{8}{144}{2} &
		\FthErr{8}{235}{2} &
		\FthErr{8}{325}{2} &
		\FthErr{8}{1500}{2} &
		\FthErr{8}{high}{2} &
		8.3 \\

		\bottomrule
		
	\end{tabular}
	
\end{table*}

\subsection{Synchrotron emission: in situ or external?}

\begin{figure*}[t]
	\centering
	
	\begin{subfigure}[t]{0.48\textwidth}
		\centering
		\includegraphics[width=\textwidth]
		{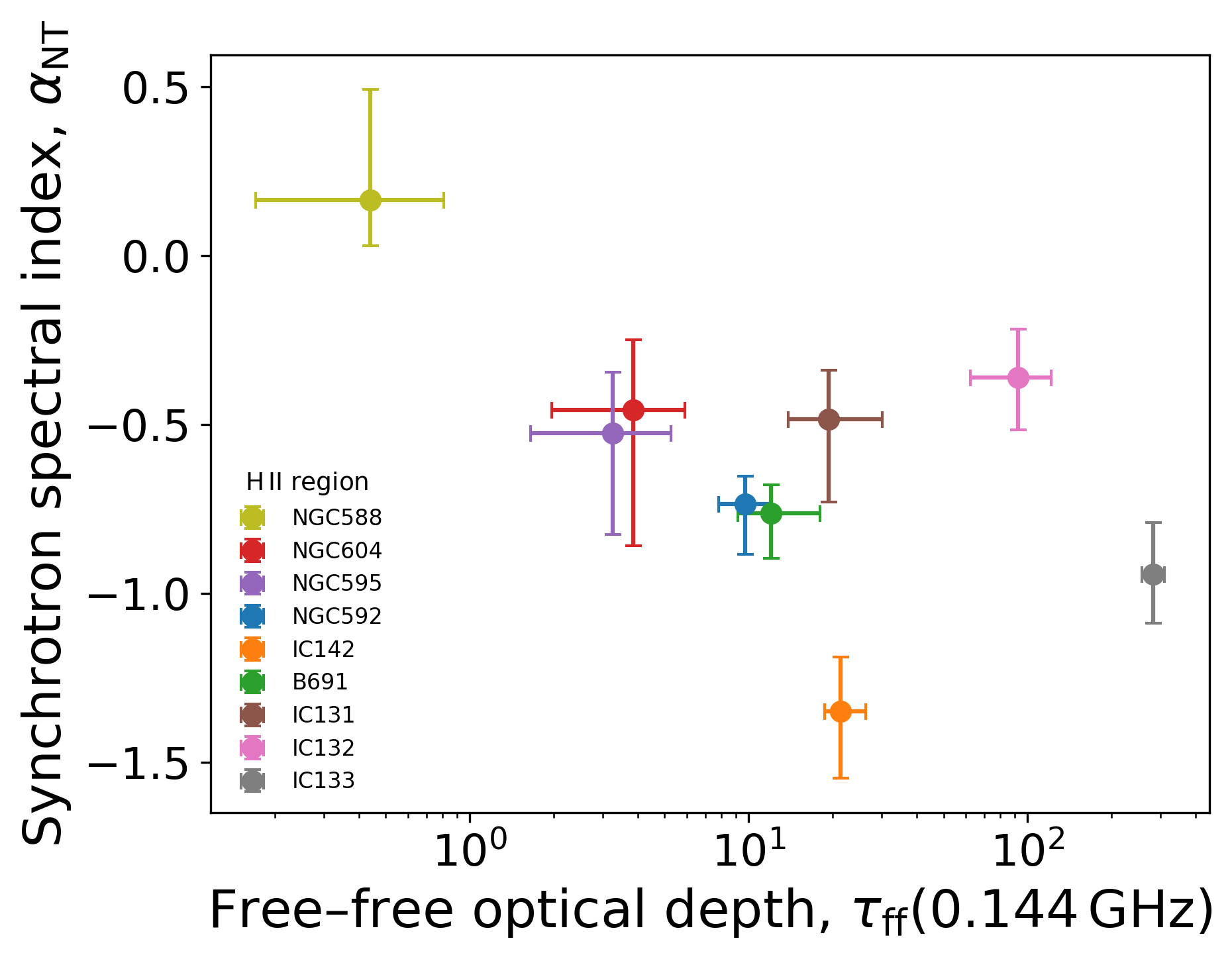}
		
		\label{fig:alpha-nt-vs-tau}
	\end{subfigure}
	\hfill
	\begin{subfigure}[t]{0.48\textwidth}
		\centering
		\includegraphics[width=\textwidth]
		{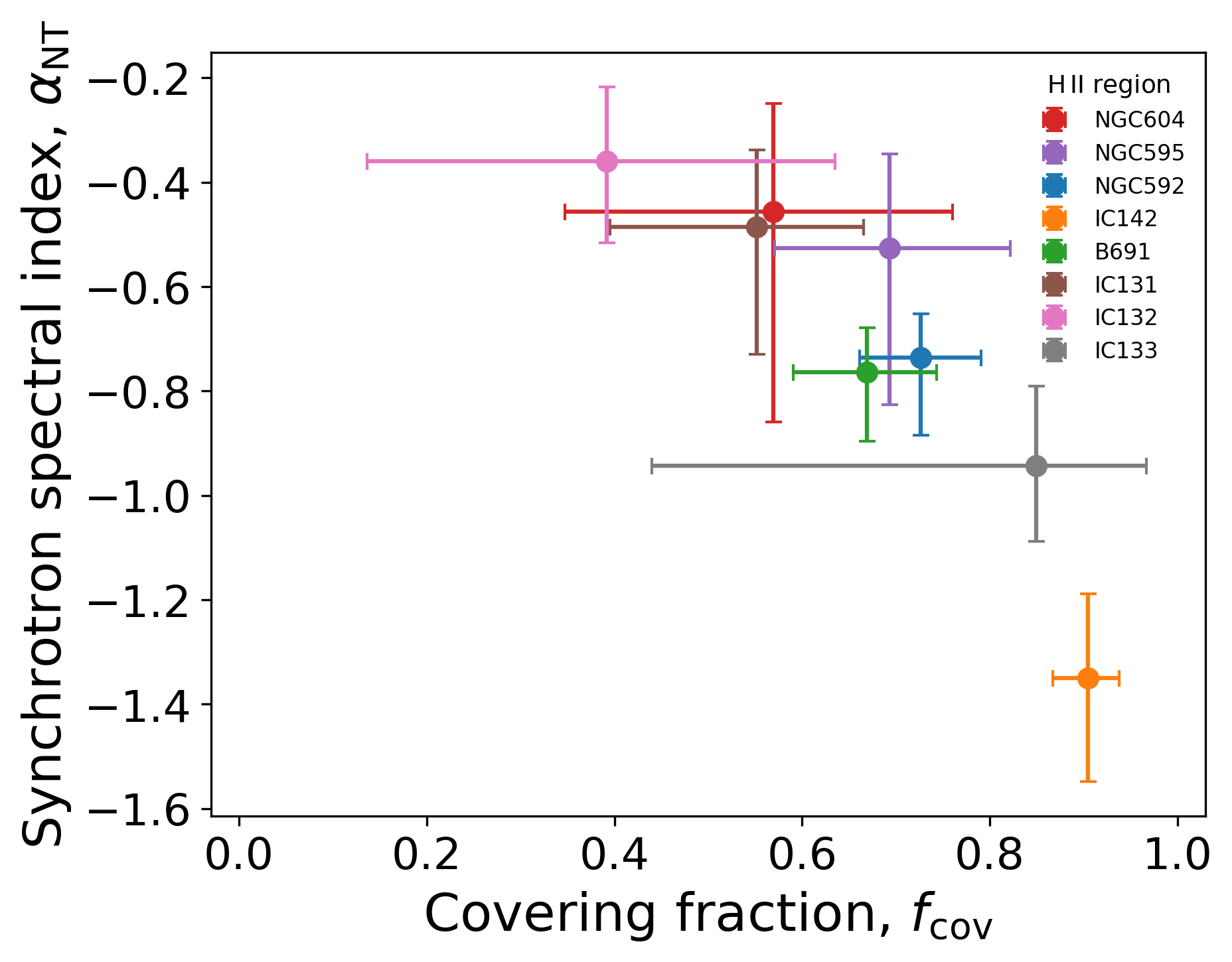}
		
		\label{fig:alpha-nt-vs-fcov}
	\end{subfigure}
	
\caption{Relations between the fitted intrinsic nonthermal spectral index and the free--free absorption parameters. Left: $\alpha_{\rm NT}$ versus $\tau_{\rm ff}(144\,\mathrm{MHz})$. Right: $\alpha_{\rm NT}$ versus $f_{\rm cov}$ for the eight regions described by the inhomogeneous FFA model. Error bars indicate the 16th--84th percentile uncertainties. The $\alpha_{\rm NT}$--$f_{\rm cov}$ relation was further quantified by propagating the full joint posterior distributions of the two parameters, as described in the text.}
	\label{fig:alpha-nt-combined}
\end{figure*}

Fig.~\ref{fig:alpha-nt-combined} compares the fitted intrinsic synchrotron spectral index, $\alpha_{\rm NT}$, with the free--free optical depth and covering fraction. Here, $\alpha_{\rm NT}$ represents the intrinsic, pre-absorption synchrotron spectral index in the adopted model. The left panel of Fig.~\ref{fig:alpha-nt-combined} shows no simple monotonic relation between $\alpha_{\rm NT}$ and $\tau_{\rm ff}(144\,\mathrm{MHz})$. Regions with similarly large optical depths can have substantially different fitted synchrotron indices. For example, IC~142 and IC~133 have steep fitted spectra, with $\alpha_{\rm NT}\approx-1$, whereas IC~132 has a much flatter index of approximately $-0.4$ despite its large optical depth. These differences show that optical depth alone does not determine the fitted synchrotron spectral slope.
The right panel of Fig.~\ref{fig:alpha-nt-combined} shows a negative tendency between the fitted nonthermal spectral index and covering fraction.	Regions with larger covering fractions generally have steeper fitted synchrotron spectra. To account for the uncertainties and covariance between $\alpha_{\rm NT}$ and $f_{\rm cov}$, we calculated the source-to-source correlation using paired samples from the joint MCMC posterior distributions of the eight regions fitted with the inhomogeneous FFA model. The resulting Spearman coefficient has a median value of $\rho=-0.74$, with 98.9\% of posterior realisations yielding a negative correlation. The tendency also persists in the tested source subsets and under alternative prior choices, although IC~142 has an appreciable influence on its strength. These results support the negative tendency within the adopted inhomogeneous FFA framework, without establishing a unique physical explanation for it.
Synchrotron emission produced locally in active star-forming regions is generally expected to have a relatively flat spectrum, with $\alpha_{\rm NT}\sim-0.5$ to $-0.7$ \citep{F2007b,F2013a,2022MNRAS.515.1158G}. If all of the synchrotron emission were produced within or behind the ionised region, then most of it should be strongly attenuated in sources having both $\tau_{\rm ff}\gg1$ and large $f_{\rm cov}$. The relatively steep fitted synchrotron spectra of IC~133 and IC~142 may therefore be consistent with contributions from diffuse synchrotron emission in the foreground or along lines of sight not covered by the absorbing gas. However, the integrated SEDs do not uniquely establish the origin or location of this emission.
A similar effect has been used to study the distribution of cosmic-ray electrons (CREs) in the Milky Way. At sufficiently low frequencies, optically thick \ion{H}{ii} regions act as absorption screens, attenuating synchrotron emission originating behind the ionised gas while leaving foreground emission visible \citep{Kassim1988,Nord2006}. For regions at known distances, this effect provides a means of separating foreground and background synchrotron contributions and probing the distribution of CRE-related synchrotron emissivity along the line of sight, an approach sometimes referred to as CRE tomography. By analogy, the partial covering inferred for the giant \ion{H}{ii} regions in M33 may reflect different contributions from locally absorbed and more extended synchrotron emission. However, unlike spatially resolved Galactic absorption measurements, our integrated SEDs cannot independently determine the locations or emissivities of these components.

\subsection{Possible implications for the absence of FFA flattening in edge-on disk galaxies}
\label{subsec:edge-on-ffa}
The resolved behaviour of the \ion{H}{ii} regions studied here may provide qualitative context for interpreting integrated low-frequency radio spectra of galaxies, although our sample does not directly test an inclination dependence. In a simple homogeneous geometry, a longer path through an ionised disk could increase the amount of free--free absorption toward highly inclined systems. If the synchrotron-emitting medium were uniformly covered by the absorbing gas, this would tend to produce stronger low-frequency flattening or turnovers.
The low-frequency flux deficit reported by \citet{Is1} was initially
interpreted as free--free absorption by a cool ionised component
distributed throughout galactic disks. Under this interpretation, the
absorption was expected to increase with galaxy inclination.
However, the reanalysis by \citet{hummel} questioned the proposed
inclination dependence and suggested that cosmic-ray electron
propagation and energy losses could instead contribute to the
spectral curvature. Similarly, \citet{marvil} found significant
curvature in the mean radio spectra of nearby galaxies, but no clear
relation between low-frequency flattening and galaxy inclination.
Using integrated radio spectra of 106 nearby galaxies,
\citet{Chyzy2018} also found no tendency for highly inclined galaxies
to have flatter low-frequency spectra. Their radiative-transfer
modelling showed that, in normal star-forming galaxies, free--free
absorption may be clearly detectable within individual star-forming
regions while producing only a weak signature in the integrated
galaxy spectrum. In their models, the global FFA signature of an
M51-like galaxy becomes prominent only at frequencies considerably
below the frequency range considered here, whereas stronger
absorption can extend to higher frequencies in compact starburst
galaxies.
Resolved observations of the edge-on galaxy NGC~891 provide further
support for this distinction between local and global spectral
behaviour. \citet{Mulcahy2018} detected low-frequency spectral
flattening caused by free--free absorption in star-forming regions of
the disk, while the galaxy also contains an extended synchrotron halo
whose spectrum steepens away from the disk. Thus, local FFA can be
present in an edge-on disk without necessarily producing a strongly
flattened integrated radio spectrum.
Our results provide a qualitative illustration of how local free--free absorption can coexist with less absorbed synchrotron emission. The fitted optical depth and covering fraction are not simply coupled, so a large opacity along covered lines of sight does not necessarily imply that all synchrotron emission within the aperture is subject to the same absorption.
A similar superposition of absorbed emission from individual star-forming complexes and more extended synchrotron emission from the disk or halo could dilute the free--free absorption signature in an integrated galaxy spectrum. This interpretation remains a qualitative hypothesis that needs to be tested further using a larger sample	of giant \ion{H}{ii} regions in galaxies spanning a	range of inclinations.
\section{Conclusions}\label{co}
We investigated the radio continuum SEDs of nine giant \ion{H}{ii} regions in M33 using LOFAR, GMRT, and archival VLA observations from 144~MHz to GHz frequencies. Our main conclusions are as follows.
\begin{enumerate}
\item The radio SEDs indicate that free--free absorption plays an important role in shaping the thermal and nonthermal emission of giant \ion{H}{ii} regions. The inhomogeneous FFA model is adopted for eight regions, while the homogeneous FFA model is adopted for NGC~588. For NGC~588, NGC~604, and NGC~595, however, alternative models remain statistically competitive. At 144~MHz, the inferred optical depths vary considerably, from approximately 3 in NGC~595 and NGC~604 to 280 in IC~133, while NGC~588 has a substantially lower optical depth of about 0.4.
\item The emergent thermal fraction at 144~MHz ranges from nearly zero in the most strongly absorbed regions to approximately 28\% in NGC~604, whereas NGC~588 has a higher thermal fraction of about 84\%. The thermal fraction generally decreases with increasing free--free optical depth, reflecting the influence of absorption on the observed radio emission rather than a reduction in the intrinsic thermal emission.
\item The fitted free--free optical depth and covering fraction show no simple one-to-one relation, as regions with comparable optical depths can have substantially different covering fractions. This suggests that both the opacity of the ionised gas and its coverage of the synchrotron-emitting region influence the low-frequency SEDs. The fitted nonthermal spectral indices range from approximately $-0.36$ in IC~132 to $-1.35$ in IC~142 among the eight regions described by inhomogeneous FFA.
\item The coexistence of locally absorbed synchrotron emission and more extended, less absorbed diffuse emission provides a possible qualitative explanation for weak integrated low-frequency FFA signatures in inclined galaxies. The present sample does not directly test an inclination dependence, so this interpretation should be regarded as a qualitative hypothesis.
\end{enumerate}

\begin{acknowledgements}
	We thank Rainer Beck for his insightful discussions and helpful comments on the manuscript. FST acknowledges the support from the DYNAVERSE Cluster of Excellence (Cologne – Bonn) which is
Funded by the Deutsche Forschungsgemeinschaft (DFG, German Research
Foundation) under Germany's Excellence Strategy – EXC 3037 – 533607693.
\end{acknowledgements}
\bibliographystyle{aa}
\bibliography{aa}
\begin{appendix}
	\section{Aperture definition and integrated flux measurements}
	\label{app:apertures}
	In this study we report an observationally motivated $1\sigma$ isophotal
	radius for the \ion{H}{ii} regions. This radius is tied to the local
	background estimate and to the image sampling; it is therefore an
	observational measure rather than a direct physical Str\"omgren radius
	and should be compared across datasets only when the thresholding and
	resolution are explicitly stated.
	
	The 1$\sigma$ isophotal radius is defined by forming a mask of
	pixels whose H$\alpha$ intensity exceeds the local background
	plus $1\sigma$, i.e.\ background $+1\times\sigma_{\rm rms}$.
	From the connected component that corresponds to the source
	we measure the pixel area $A_{\rm pix}$ and report
	the equivalent circular radius
	\begin{equation}
		R_{1\sigma} =
		\sqrt{\frac{A_{\rm pix}\,p^{2}}{\pi}}\,,
	\end{equation}
	with $p$ the pixel scale in arcseconds. This measure is fast,
	reproducible, and appropriate for compact regions where a simple
	isophotal aperture captures the detectable emission.
	
	All angular radii are listed in arcseconds and converted to physical
	units using
	\[
	R\,(\mathrm{pc}) = R\,(\arcsec) \times (D \times 10^{3})/206265,
	\]
	here we adopt $D = 840$~kpc. For reproducibility the analysis pipeline
	saves per-object mask Flexible Image Transport System (FITS) files, diagnostic plots, and the tabulated
	centres and radii. Finally, we note that the radius depends on the
	local noise estimate and the instrumental point-spread function.
	The adopted centres and $1\sigma$ optical-isophotal radii of the
	nine regions are listed in Table~\ref{tab:apertures}. The source
	centres were determined from the H$\alpha$ image, and the quoted
	radii correspond to the equivalent circular radii,
	$R_{\rm opt}\equiv R_{1\sigma}$, derived from the connected
	emission above the local background plus one rms noise level.
	The same aperture definition was applied to the beam-matched
	radio maps at all frequencies.
	\begin{table}[H]
		\caption{Adopted circular apertures for integrated flux measurements. Centres are in FK5 (J2000).}
		\label{tab:apertures}
		\centering
		\setlength{\tabcolsep}{6pt}
		\renewcommand{\arraystretch}{1.1}
		\begin{tabular}{lccc}
			\hline\hline
			Region & R.A. (deg) & Dec. (deg) & Radius ($\arcsec$) \\
			\hline
			NGC~588      & 23.1914167 & 30.6475278 & 30 \\
			NGC~604      & 23.6382917 & 30.7848889 & 50 \\
			NGC~595      & 23.3909417 & 30.6915583 & 44 \\
			NGC~592      & 23.2987083 & 30.6449444 & 35 \\
			IC~142       & 23.4801433 & 30.7574142 & 30 \\
			B~691         & 23.5687500 & 30.8643056 & 25 \\
			IC~131       & 23.2975000 & 30.7541667 & 22 \\
			IC~132       & 23.3163333 & 30.9456250 & 30 \\
			IC~133       & 23.3180612 & 30.8805288 & 22 \\

			\hline\hline
		\end{tabular}
	\end{table}
	\subsection{Common resolution and reference mask}
	\label{app:mask}
	
	All radio maps (144~MHz, 235~MHz, 325~MHz, 1.5~GHz, and 6.3~GHz) were
	convolved to a common angular resolution of 15\arcsec and regridded onto
	the same pixel scale and astrometric frame. To enforce that the same
	on-sky pixels contribute to the flux at every frequency, we adopted
	the 235~MHz image as the reference for defining the valid measurement
	region, since it has the lowest surface-brightness sensitivity among
	our data products. We clipped the 235~MHz map at zero level to
	suppress negative bowls and low-level artefacts, converted the result
	to a binary mask, and multiplied this mask into all other beam-matched
	maps prior to photometry.
	
	\subsection{Background subtraction and uncertainties}
	\label{app:background}
	
	For each frequency map, the local background level, taken as the
	sigma-clipped mean in an annulus at $1.5$--$2.5\times$ the aperture
	radius surrounding the source aperture, was subtracted, and then
	the background-subtracted emission inside the aperture was integrated
	to obtain $S_{\nu}$. This background subtraction is distinct from the
	estimation of the rms uncertainty: the statistical uncertainty was
	estimated from the map rms noise $\sigma_{\rm rms}$, measured as the
	sigma-clipped standard deviation in the same annulus and scaled by
	the number of independent beams within the aperture. It was combined
	in quadrature with the flux-scale calibration uncertainty of each data set.
	These integrated flux densities constitute the input to the SED fitting and
	to the thermal/nonthermal decomposition presented in the main text.

\section{C-band flux densities}	
C-band flux densities for the five giant \ion{H}{ii} regions with C-band coverage are gathered in Table~\ref{tab:cband_photometry}. The central frequency of each sub-band is listed in the second column of the table. Flux densities are the $1\sigma$-cut measurements $S_{\rm 1\sigma}\pm\sigma_{\rm 1\sigma}$ in mJy. M33I\_sub1 is tabulated for completeness but excluded from the SED modelling owing to systematic band-edge calibration bias. The remaining 15 sub-band measurements were used in place of the broadband 6.3~GHz measurement for these five sources.	
	\begin{table*}[t]
		\centering
		\caption{C-band flux densities for the five giant \ion{H}{ii} regions with C-band coverage.}
		\label{tab:cband_photometry}
		
		\setlength{\tabcolsep}{4pt}
		\renewcommand{\arraystretch}{1.12}
		
		\begin{tabular}{lcccccc}
			\toprule
			Map & $\nu$ (GHz) & NGC~604 & NGC~595 & NGC~592 & IC~142 & IC~131 \\
			&             & (mJy)   & (mJy)   & (mJy)   & (mJy)  & (mJy)  \\
			\midrule
			M33I\_sub1  & 5.050 & $61.73 \pm 3.12$ & $21.71 \pm 1.19$ & $4.15 \pm 0.45$ & $4.35 \pm 0.46$ & $4.20 \pm 0.35$ \\
			M33I\_sub2  & 5.178 & $50.48 \pm 2.55$ & $17.54 \pm 0.95$ & $3.47 \pm 0.36$ & $3.81 \pm 0.36$ & $3.36 \pm 0.27$ \\
			M33I\_sub3  & 5.306 & $50.05 \pm 2.53$ & $17.19 \pm 0.93$ & $3.42 \pm 0.32$ & $3.84 \pm 0.37$ & $3.12 \pm 0.27$ \\
			M33I\_sub4  & 5.434 & $49.58 \pm 2.50$ & $17.21 \pm 0.93$ & $3.46 \pm 0.31$ & $3.86 \pm 0.35$ & $3.23 \pm 0.28$ \\
			M33I\_sub5  & 5.562 & $49.57 \pm 2.50$ & $17.10 \pm 0.92$ & $3.35 \pm 0.32$ & $3.85 \pm 0.35$ & $3.27 \pm 0.27$ \\
			M33I\_sub6  & 5.690 & $49.30 \pm 2.49$ & $17.15 \pm 0.92$ & $3.37 \pm 0.30$ & $3.85 \pm 0.35$ & $3.36 \pm 0.27$ \\
			M33I\_sub7  & 5.818 & $48.73 \pm 2.46$ & $16.99 \pm 0.92$ & $3.21 \pm 0.32$ & $3.87 \pm 0.38$ & $3.27 \pm 0.28$ \\
			M33I\_sub8  & 5.946 & $48.33 \pm 2.44$ & $17.03 \pm 0.91$ & $3.08 \pm 0.31$ & $3.93 \pm 0.38$ & $3.11 \pm 0.27$ \\
			M33I\_sub9  & 6.693 & $46.88 \pm 2.38$ & $16.46 \pm 0.90$ & $2.73 \pm 0.28$ & $3.69 \pm 0.40$ & $3.30 \pm 0.28$ \\
			M33I\_sub10 & 6.821 & $48.01 \pm 2.42$ & $16.91 \pm 0.90$ & $3.14 \pm 0.28$ & $3.74 \pm 0.35$ & $3.37 \pm 0.28$ \\
			M33I\_sub11 & 6.949 & $49.02 \pm 2.48$ & $17.12 \pm 0.92$ & $3.13 \pm 0.30$ & $3.87 \pm 0.36$ & $3.30 \pm 0.27$ \\
			M33I\_sub12 & 7.077 & $49.20 \pm 2.49$ & $17.04 \pm 0.92$ & $3.11 \pm 0.30$ & $3.96 \pm 0.36$ & $3.33 \pm 0.29$ \\
			M33I\_sub13 & 7.205 & $48.07 \pm 2.43$ & $16.78 \pm 0.90$ & $3.06 \pm 0.29$ & $3.79 \pm 0.36$ & $3.29 \pm 0.27$ \\
			M33I\_sub14 & 7.333 & $48.32 \pm 2.45$ & $16.94 \pm 0.91$ & $2.84 \pm 0.29$ & $3.65 \pm 0.36$ & $3.36 \pm 0.29$ \\
			M33I\_sub15 & 7.461 & $48.51 \pm 2.45$ & $16.59 \pm 0.89$ & $2.74 \pm 0.30$ & $3.65 \pm 0.35$ & $3.44 \pm 0.27$ \\
			M33I\_sub16 & 7.589 & $48.35 \pm 2.45$ & $16.64 \pm 0.91$ & $2.89 \pm 0.33$ & $3.77 \pm 0.41$ & $3.36 \pm 0.29$ \\
			\bottomrule
		\end{tabular}
	\end{table*}
\section{Thermal and nonthermal flux components}
\label{app:flux_components}

Tables~\ref{tab:thermal_components} and
	\ref{tab:nonthermal_components} present the posterior-derived
	thermal and nonthermal flux components for the nine giant
	\ion{H}{ii} regions, evaluated within their respective adopted
	SED models. To facilitate direct comparison with the optical-depth
	values in Table~\ref{tab:tau_8hii_regions}, the components are
	reported at the same reference frequencies: 144, 235, and
	325~MHz, 1.5~GHz, and either 6.3 or 8.3~GHz. The 8.3~GHz
	reference frequency is used for NGC~588, IC~132, and IC~133,
	while 6.3~GHz is used for the remaining regions. For the five
	regions with valid C-band coverage, the 6.3~GHz components are
	posterior model evaluations within the C-band frequency range
	and do not represent an additional broadband measurement used in the
	SED fitting. Values are given in mJy and correspond to posterior
	medians with 16th--84th percentile uncertainties.

\pgfplotstableread[
col sep=comma
]{8HII_Sth_reference_frequencies.csv}\SthRefTable

\pgfplotstableread[
col sep=comma
]{8HII_Snt_reference_frequencies.csv}\SntRefTable

\newcommand{\SthErr}[3]{%
	\begingroup
	\pgfplotstablegetelem{#1}{Sth_#2_median}\of\SthRefTable%
	\edef\CompMed{\pgfplotsretval}%
	\pgfplotstablegetelem{#1}{Sth_#2_err_minus}\of\SthRefTable%
	\edef\CompMinus{\pgfplotsretval}%
	\pgfplotstablegetelem{#1}{Sth_#2_err_plus}\of\SthRefTable%
	\edef\CompPlus{\pgfplotsretval}%
	$\pgfmathprintnumber[
	fixed,
	precision=#3,
	fixed zerofill
	]{\CompMed}
	^{+\pgfmathprintnumber[
		fixed,
		precision=#3,
		fixed zerofill
		]{\CompPlus}}
	_{-\pgfmathprintnumber[
		fixed,
		precision=#3,
		fixed zerofill
		]{\CompMinus}}$%
	\endgroup
}

\newcommand{\SntErr}[3]{%
	\begingroup
	\pgfplotstablegetelem{#1}{Snt_#2_median}\of\SntRefTable%
	\edef\CompMed{\pgfplotsretval}%
	\pgfplotstablegetelem{#1}{Snt_#2_err_minus}\of\SntRefTable%
	\edef\CompMinus{\pgfplotsretval}%
	\pgfplotstablegetelem{#1}{Snt_#2_err_plus}\of\SntRefTable%
	\edef\CompPlus{\pgfplotsretval}%
	$\pgfmathprintnumber[
	fixed,
	precision=#3,
	fixed zerofill
	]{\CompMed}
	^{+\pgfmathprintnumber[
		fixed,
		precision=#3,
		fixed zerofill
		]{\CompPlus}}
	_{-\pgfmathprintnumber[
		fixed,
		precision=#3,
		fixed zerofill
		]{\CompMinus}}$%
	\endgroup
}

\begin{table*}[t]
	\centering
	
	\caption{
			Posterior-derived thermal free--free flux component,
			$S_{\rm th}$, for the nine giant \ion{H}{ii} regions.}
	
	\label{tab:thermal_components}
	
	\setlength{\tabcolsep}{5pt}
	\renewcommand{\arraystretch}{1.15}
	
	\begin{tabular}{lcccccc}
		
		\toprule
		
		Region &
		144~MHz &
		235~MHz &
		325~MHz &
		1.5~GHz &
		6.3/8.3~GHz &
		$\nu_{\rm high}$ (GHz) \\
		
		\midrule
		
		NGC~588 &
		\SthErr{0}{144}{2} &
		\SthErr{0}{235}{2} &
		\SthErr{0}{325}{2} &
		\SthErr{0}{1500}{2} &
		\SthErr{0}{high}{2} &
		8.3 \\
		
		NGC~604 &
		\SthErr{1}{144}{2} &
		\SthErr{1}{235}{2} &
		\SthErr{1}{325}{2} &
		\SthErr{1}{1500}{2} &
		\SthErr{1}{high}{2} &
		6.3 \\
		
		NGC~595 &
		\SthErr{2}{144}{2} &
		\SthErr{2}{235}{2} &
		\SthErr{2}{325}{2} &
		\SthErr{2}{1500}{2} &
		\SthErr{2}{high}{2} &
		6.3 \\
		
		NGC~592 &
		\SthErr{3}{144}{2} &
		\SthErr{3}{235}{2} &
		\SthErr{3}{325}{2} &
		\SthErr{3}{1500}{2} &
		\SthErr{3}{high}{2} &
		6.3 \\
		
		IC~142 &
		\SthErr{4}{144}{2} &
		\SthErr{4}{235}{2} &
		\SthErr{4}{325}{2} &
		\SthErr{4}{1500}{2} &
		\SthErr{4}{high}{2} &
		6.3 \\
		
		B~691 &
		\SthErr{5}{144}{2} &
		\SthErr{5}{235}{2} &
		\SthErr{5}{325}{2} &
		\SthErr{5}{1500}{2} &
		\SthErr{5}{high}{2} &
		6.3 \\
		
		IC~131 &
		\SthErr{6}{144}{2} &
		\SthErr{6}{235}{2} &
		\SthErr{6}{325}{2} &
		\SthErr{6}{1500}{2} &
		\SthErr{6}{high}{2} &
		6.3 \\
		
		IC~132 &
		\SthErr{7}{144}{2} &
		\SthErr{7}{235}{2} &
		\SthErr{7}{325}{2} &
		\SthErr{7}{1500}{2} &
		\SthErr{7}{high}{2} &
		8.3 \\
		
		IC~133 &
		\SthErr{8}{144}{2} &
		\SthErr{8}{235}{2} &
		\SthErr{8}{325}{2} &
		\SthErr{8}{1500}{2} &
		\SthErr{8}{high}{2} &
		8.3 \\
		
		\bottomrule
		
	\end{tabular}
	
\end{table*}

\begin{table*}[t]
	\centering
	
	\caption{Posterior-derived emergent nonthermal synchrotron flux component, $S_{\rm nt}$, for the nine giant \ion{H}{ii} regions.}
	
	\label{tab:nonthermal_components}
	
	\setlength{\tabcolsep}{5pt}
	\renewcommand{\arraystretch}{1.15}
	
	\begin{tabular}{lcccccc}
		
		\toprule
		
		Region &
		144~MHz &
		235~MHz &
		325~MHz &
		1.5~GHz &
		6.3/8.3~GHz &
		$\nu_{\rm high}$ (GHz) \\
		
		\midrule
		
		NGC~588 &
		\SntErr{0}{144}{2} &
		\SntErr{0}{235}{2} &
		\SntErr{0}{325}{2} &
		\SntErr{0}{1500}{2} &
		\SntErr{0}{high}{2} &
		8.3 \\
		
		NGC~604 &
		\SntErr{1}{144}{2} &
		\SntErr{1}{235}{2} &
		\SntErr{1}{325}{2} &
		\SntErr{1}{1500}{2} &
		\SntErr{1}{high}{2} &
		6.3 \\
		
		NGC~595 &
		\SntErr{2}{144}{2} &
		\SntErr{2}{235}{2} &
		\SntErr{2}{325}{2} &
		\SntErr{2}{1500}{2} &
		\SntErr{2}{high}{2} &
		6.3 \\
		
		NGC~592 &
		\SntErr{3}{144}{2} &
		\SntErr{3}{235}{2} &
		\SntErr{3}{325}{2} &
		\SntErr{3}{1500}{2} &
		\SntErr{3}{high}{2} &
		6.3 \\
		
		IC~142 &
		\SntErr{4}{144}{2} &
		\SntErr{4}{235}{2} &
		\SntErr{4}{325}{2} &
		\SntErr{4}{1500}{2} &
		\SntErr{4}{high}{2} &
		6.3 \\
		
		B~691 &
		\SntErr{5}{144}{2} &
		\SntErr{5}{235}{2} &
		\SntErr{5}{325}{2} &
		\SntErr{5}{1500}{2} &
		\SntErr{5}{high}{2} &
		6.3 \\
		
		IC~131 &
		\SntErr{6}{144}{2} &
		\SntErr{6}{235}{2} &
		\SntErr{6}{325}{2} &
		\SntErr{6}{1500}{2} &
		\SntErr{6}{high}{2} &
		6.3 \\
		
		IC~132 &
		\SntErr{7}{144}{2} &
		\SntErr{7}{235}{2} &
		\SntErr{7}{325}{2} &
		\SntErr{7}{1500}{2} &
		\SntErr{7}{high}{2} &
		8.3 \\
		
		IC~133 &
		\SntErr{8}{144}{2} &
		\SntErr{8}{235}{2} &
		\SntErr{8}{325}{2} &
		\SntErr{8}{1500}{2} &
		\SntErr{8}{high}{2} &
		8.3 \\
		
		\bottomrule
		
	\end{tabular}
	
\end{table*}
	
\end{appendix}

\end{document}